\pdfoutput=1
\documentclass[sigconf,nonacm]{acmart}
\usepackage{booktabs}
\usepackage{multirow}
\usepackage{tabularx}
\usepackage{array}
\usepackage{acronym}
\usepackage{tikz}
\usetikzlibrary{arrows.meta,positioning,fit,calc,backgrounds}
\usepackage{pgfplots}
\pgfplotsset{compat=1.18}
\usepackage{enumitem}
\newcommand{\figlabelfont}{\rmfamily\fontsize{7}{8}\selectfont}
\newcommand{\figdetailfont}{\rmfamily\fontsize{6}{7}\selectfont}
\newcommand{\designstep}[1]{\raisebox{0.25ex}{\tikz[baseline=(cs.base)]{\node[circle,draw,line width=0.2pt,inner sep=0.2pt,minimum size=0.72em,font=\fontsize{5}{5}\selectfont\bfseries](cs){#1};}}}
\acrodef{5gc}[5GC]{5G Core}
\acrodef{amf}[AMF]{Access and Mobility Management Function}
\acrodef{apt}[APT]{Advanced Persistent Threat}
\acrodef{as}[AS]{Access Stratum}
\acrodef{cp}[CP]{control plane}
\acrodef{bbu}[BBU]{Baseband Unit}
\acrodef{cots}[COTS]{commercial off-the-shelf}
\acrodef{cu}[CU]{Central Unit}
\acrodef{cucp}[CU-CP]{Central Unit--Control Plane}
\acrodef{cuup}[CU-UP]{Central Unit--User Plane}
\acrodef{dos}[DoS]{denial of service}
\acrodef{drb}[DRB]{Data Radio Bearer}
\acrodef{dtls}[DTLS]{Datagram Transport Layer Security}
\acrodef{du}[DU]{Distributed Unit}
\acrodef{e1ap}[E1AP]{E1 Application Protocol}
\acrodef{f1ap}[F1AP]{F1 Application Protocol}
\acrodef{gnb}[gNB]{next-generation Node~B}
\acrodef{gtp}[GTP]{GPRS Tunnelling Protocol}
\acrodef{gtpu}[GTP-U]{GPRS Tunnelling Protocol User Plane}
\acrodef{hsts}[HSTS]{HTTP Strict Transport Security}
\acrodef{iab}[IAB]{Integrated Access and Backhaul}
\acrodef{u2n}[U2N]{UE-to-Network}
\acrodef{ie}[IE]{Information Element}
\acrodef{ipsec}[IPsec]{Internet Protocol Security}
\acrodef{mbs}[MBS]{Multicast and Broadcast Services}
\acrodef{mitm}[MitM]{machine-in-the-middle}
\acrodef{nas}[NAS]{Non-Access Stratum}
\acrodef{oran}[O-RAN]{Open RAN}
\acrodef{pdcp}[PDCP]{Packet Data Convergence Protocol}
\acrodef{pdu}[PDU]{Protocol Data Unit}
\acrodef{ngran}[NG-RAN]{Next Generation Radio Access Network}
\acrodef{ran}[RAN]{Radio Access Network}
\acrodef{ric}[RIC]{RAN Intelligent Controller}
\acrodef{rrc}[RRC]{Radio Resource Control}
\acrodef{ru}[RU]{Radio Unit}
\acrodef{sctp}[SCTP]{Stream Control Transmission Protocol}
\acrodef{sdap}[SDAP]{Service Data Adaptation Protocol}
\acrodef{sib}[SIB]{System Information Block}
\acrodef{smf}[SMF]{Session Management Function}
\acrodef{teid}[TEID]{Tunnel Endpoint Identifier}
\acrodef{ue}[UE]{User Equipment}
\acrodef{up}[UP]{user plane}
\acrodef{upf}[UPF]{User Plane Function}

\newcolumntype{Y}{>{\raggedright\arraybackslash}X}
\newcommand{\repourl}{\url{https://github.com/PanterasCy/F1-C-E1-STRIDE}}

\newcommand{\mh}[1]{}

\begin{document}

\title{CU on the Other Side: Breaking the 5G Control/User Plane Boundary}

\author{Sotiris Michaelides}
\email{michaelides@spice.rwth-aachen.de}
\affiliation{%
  \institution{RWTH Aachen University}
  \city{Aachen}
  \country{Germany}}

\author{Jan-Frederik Nieburg}
\email{jan.nieburg@rwth-aachen.de}
\affiliation{%
  \institution{RWTH Aachen University}
  \city{Aachen}
  \country{Germany}}

\author{Christopher Zeise}
\email{christopher.zeise@rwth-aachen.de}
\affiliation{%
  \institution{RWTH Aachen University}
  \city{Aachen}
  \country{Germany}}

\author{Martin Henze}
\email{henze@spice.rwth-aachen.de}
\affiliation{%
  \institution{RWTH Aachen University}
  \city{Aachen}
  \country{Germany}}
\additionalaffiliation{%
  \institution{Fraunhofer FKIE}
  \city{Wachtberg}
  \country{Germany}}

\begin{abstract}
  The disaggregation and virtualization of the 5G radio access network allow operators to distribute base-station functions and scale them independently.
  However, this exposes previously internal communication over standardized interfaces and places network functions on shared cloud infrastructure.
  Among them, the Central Unit-Control Plane (CU-CP) is the function most likely to be hosted in the cloud, where weak workload isolation and misconfiguration make its compromise a realistic threat.
  In this paper, we investigate the security implications of a compromised CU-CP abusing its authority over the E1 and F1-C interfaces.
  We apply STRIDE threat modeling to every E1 and F1-C procedure involving the CU-CP and limit the attacker to specification-conformant messages.
  We identify 92 security findings (51 on F1-C and 41 on E1) and implement and validate 17 attacks in an open-source 5G testbed.
  Our results show that, with only a compromised CU-CP, an attacker can deny service to a single user device or an entire cell.
  More crucially, if the network is not properly segmented, the malicious CU-CP can break the control/user plane boundary and intercept, decrypt, and modify user traffic in both directions, even with user-plane ciphering and integrity protection enabled.
  Even with strict plane segmentation, a radio relay on the victim's path can decrypt and modify traffic using keys disclosed by the compromised CU-CP.
\end{abstract}



\maketitle
\acresetall

\section{Introduction}
\label{sec:intro}

5G has become a widely deployed cellular technology, with more than three billion subscriptions worldwide~\cite{ericsson2026mobility}.
To meet growing demands for capacity, scalability, and low latency, 5G shifts from monolithic, hardware-centric designs to virtualized, independently deployable components connected through standardized interfaces, including in the \ac{ngran} (which we refer to as \acs{ran})~\cite{ts38401}.
This allows operators to scale functions independently and place them from the edge to centralized cloud data centers~\cite{samsung2019vran,nokiacloudRAN}.
Due to their many benefits, disaggregation and virtualization form the basis of the \ac{oran} extension and is  expected to underpin 6G specification~\cite{ericsson20266g}.

However, RAN disaggregation exposes previously internal communication over network interfaces~\cite{michaelides2026evaluation}, while virtualization exposes network functions to vulnerabilities in shared (cloud) infrastructure.
These risks require particular consideration given the growing integration of 5G in critical infrastructure~\cite{michaelides2025assessing}.
3GPP specifies interface protection through \acs{ipsec} and \acs{dtls} and leaves the use of these protections and network subdivision to operators' discretion~\cite{michaelides2025secure}.
Even when enabled, interface protection does not prevent a compromised component from abusing its legitimate signaling privileges~\cite{mahyoub2024security}.
Documented isolation failures in cloud infrastructure make such compromise a realistic threat~\cite{melette2022telcocloud,iwaniuk2019runc,mcnamara2024leakyvessels,wiz2024nvidia}.

Because the \acs{ran} connects \acp{ue} to the \ac{5gc} and carries their traffic, a compromised \acs{ran} component or interface can disrupt service and threaten the confidentiality and integrity of user data as well as user privacy.
Despite this, prior work has focused mainly on the air interface~\cite{yang2019hiding,erni2022adaptover}, the \ac{5gc}~\cite{akon2023formal,thorn20245gac,chen2025cross}, and \ac{oran} interfaces~\cite{tiberti2022impact,klement2025endless,ganiyu2025jamming}, leaving the interfaces between disaggregated \acs{ran} components underexplored.

To address this gap, we examine the security of the \acs{ran} control-plane interfaces E1 and F1-C, assuming a compromised \ac{cucp}, the \acs{ran} component most likely to be hosted in a centralized cloud to simplify network control~\cite{michaelides2026evaluation}.
Although the plane split keeps user traffic away from the \ac{cucp}, it configures the user-plane tunnels over E1 and F1-C and supplies their keys.
To systematically assess the threat of a compromised \ac{cucp}, we apply STRIDE threat modeling~\cite{hernan2006uncover} to all E1 and F1-C procedures in which the \ac{cucp} participates and identify 92 security findings across 50 of these procedures.

To demonstrate their practical relevance, we derive 17 attacks from these findings and validate them in an open-source 5G testbed (Table~\ref{tab:impl-attacks} in Appendix~\ref{app:stride}).
In this paper, we present a subset of these attacks in detail, showing how a compromised \ac{cucp} can silently deny service to a single \ac{ue} or an entire cell.
More importantly, when the two planes are not segmented, it can cross the control/user plane boundary and redirect a commercial UE's traffic even with NEA2 ciphering and NIA2 integrity protection enabled.
Even with strict plane segmentation, a radio relay on the victim's path can decrypt and modify traffic using keys disclosed by the compromised \ac{cucp}.
More specifically our contributions are :
\begin{itemize}
    \item \textbf{A systematic threat analysis of E1 and F1-C} under a compromised-\ac{cucp} threat model motivated by cloud-hosted \acs{ran} deployments~(\S\ref{sec:threat-model}), systematically applying STRIDE threat modeling and identifying 92 findings~(\S\ref{sec:e1f1}).

    \item  \textbf{We assess the real-world applicability of our findings} by implementing and validating 17 attacks in an open-source 5G testbed~(\S\ref{sec:eval}) and examining whether the assumptions behind these attacks are realistic in operational 5G networks~(\S\ref{sec:transferability}).

    \item \textbf{Circumventing plane segmentation}, showing that a compromised \ac{cucp} can still seize a victim's user plane by disclosing its keys to an attacker-controlled radio relay~(\S\ref{sec:residual}).
\end{itemize}

\section{Background on NG-RAN}
\label{sec:background}

\begin{figure}[t]
  \centering
  \includegraphics[width=\columnwidth,pagebox=cropbox]{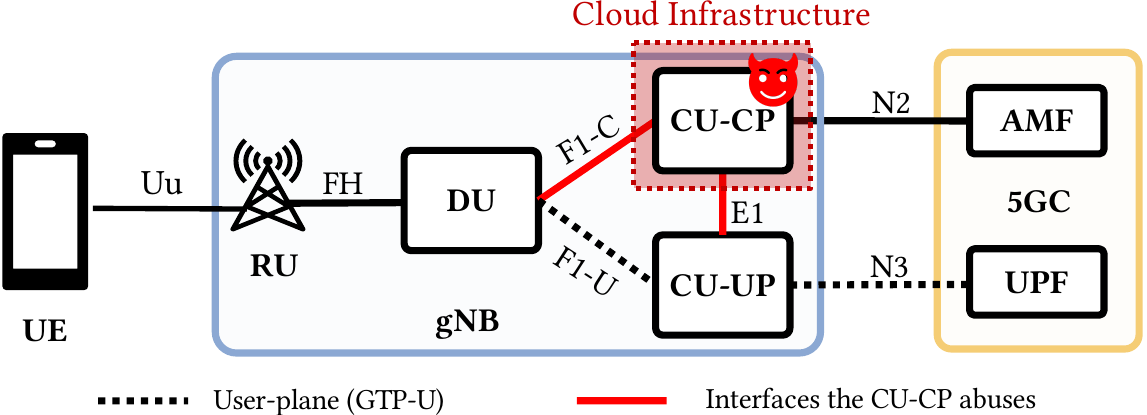}
  \caption{5G Architecture and Threat model. The compromised,  CU-CP  configures GTP-U tunnels via F1-C and E1.}
  \label{fig:ran-overview}
\end{figure}

The \ac{ran} acts as the intermediary between \acp{ue} and the \ac{5gc}, providing wireless connectivity over Uu so that \acp{ue} can access network services, as shown in Fig.~\ref{fig:ran-overview}.
It consists of base stations, called \acp{gnb}, each serving one or more cells.
In 5G, a \ac{gnb} decomposes its functionality in two ways~\cite{ts38401}.
First, the radio protocol stack is split across a \ac{ru}, a \ac{du}, and a \ac{cu}.
The \ac{du} hosts lower-layer functions, including radio scheduling, modulation, and coding. The \ac{ru} handles radio transmission.
The \ac{cu} hosts the higher layers and controls how each \ac{ue} is connected to the network.
Second, the \ac{cu} splits into a \ac{cucp} and a \ac{cuup}, reflecting 5G's separation of the control plane (signaling traffic for managing the network) and the user plane (data traffic to and from \acp{ue}).
The \ac{cucp} is the central control entity of the \ac{gnb}.
Using parameters from the core, it manages the establishment, configuration, and release of each \ac{ue}'s connection, including its security parameters.
The \ac{cuup}  forwards user data between the \ac{du} and the core and provides confidentiality and integrity protection at the \ac{pdcp} layer using the security parameters provided by the \ac{cucp}~\cite{ts38401,ts33501}.
Operators can deploy the \ac{du} and \ac{cuup} close to users to reduce latency and meet data-sovereignty requirements, while centralizing the \ac{cucp} to simplify network management~\cite{michaelides2026evaluation,michaelides2025secure,tr38806}.

\subsection{NG-RAN Interfaces}
\label{sec:bg-interfaces}
Fig.~\ref{fig:ran-overview} shows the E1 and F1 interfaces within the \acs{ran}.
F1 connects the \ac{cu} with the \ac{du} and is itself split into a control-plane part, F1-C, between the \ac{cucp} and the \ac{du}, and a user-plane part, F1-U, between the \ac{cuup} and the \ac{du}~\cite{ts38470}.
Over F1-C, the \ac{cucp} sets up and maintains the interface. It configures and activates the cells served by the \ac{du} and configures the system information they broadcast.
It also manages each \ac{ue}'s context at the \ac{du}, including its radio bearers and the F1-U tunnels that carry its user data.
F1-C carries \ac{rrc} messages between the \ac{cucp} and the \acp{ue}.
It also supports paging, tracing, and positioning.
E1 connects the \ac{cucp} with the \ac{cuup} and carries only control-plane signaling~\cite{ts37480}.
Over E1, the \ac{cucp} manages bearer contexts at the \ac{cuup}. These contexts define how the \ac{cuup} processes and forwards each \ac{ue}'s user data. They include the security configuration and keys as well as the tunnel endpoints toward the \ac{du} and the core.
F1-C and E1 use \ac{f1ap} and \ac{e1ap}, respectively, to organize signaling into procedures composed of messages and their information elements~\cite{ts38473,ts37483}.

NG-RAN forms the basis of O-RAN, which is expected to play a central role in 6G~\cite{oran2025road,ericsson20266g}.
O-RAN extends this architecture with two RAN Intelligent Controllers and additional interfaces, including A1, E2, and Y1~\cite{polese2023understanding,wypior2022open,ganiyu2025jamming}.
The NG-RAN components and interfaces remain at the core of O-RAN, with E1 and F1-C continuing to support critical procedures such as user-plane path establishment.

\subsection{User-Plane Path Establishment}
\label{sec:bg-uppath}

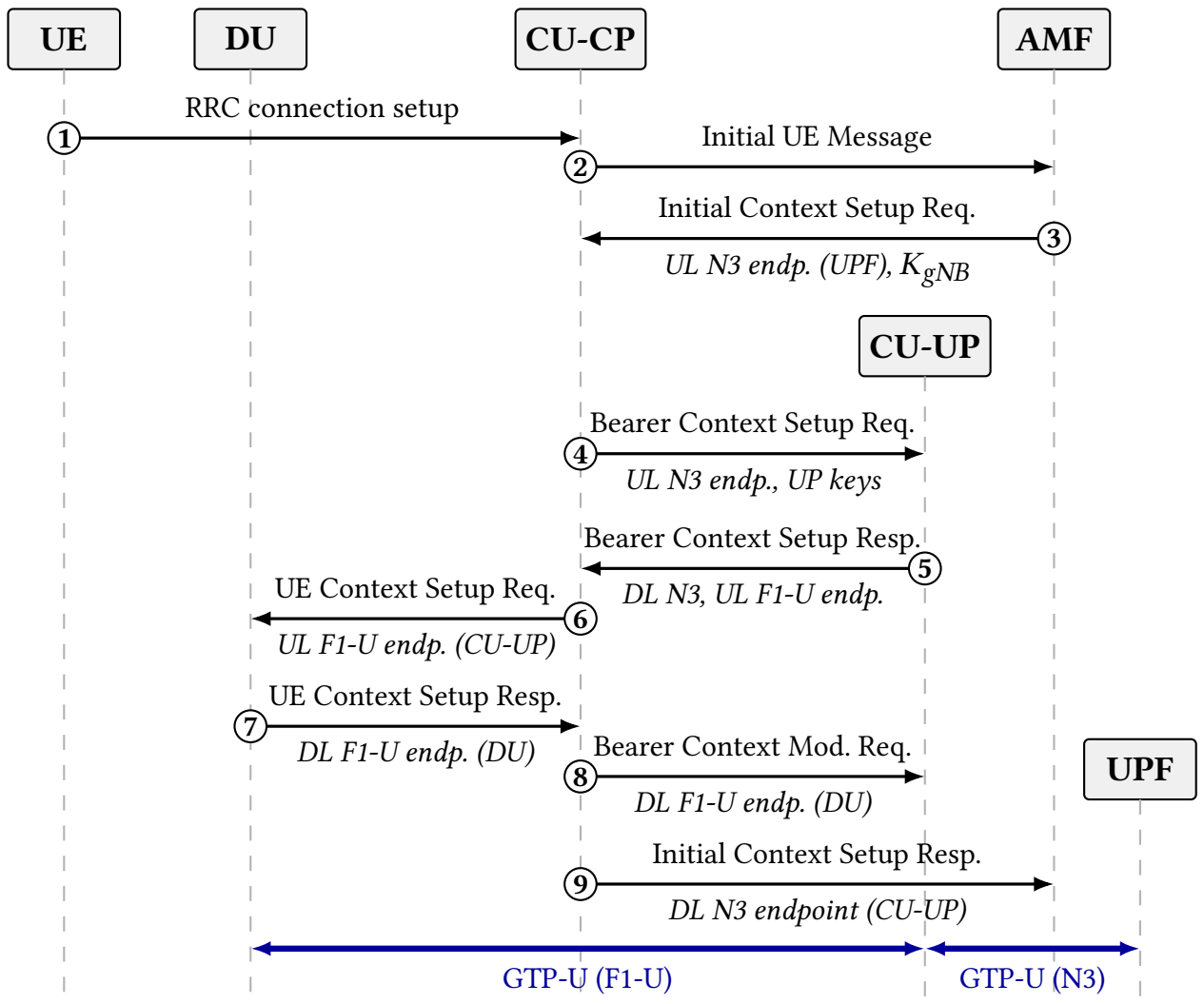
\begin{figure}[t]
\centering
\resizebox{\columnwidth}{!}{%
\begin{tikzpicture}[
  font=\figdetailfont,
  lane/.style={draw, rounded corners=1pt, fill=gray!12, minimum width=0.78cm,
               inner xsep=2pt, minimum height=0.42cm, font=\figlabelfont\bfseries},
  clane/.style={draw=red!55!black, rounded corners=1pt, fill=red!12, minimum width=0.78cm,
               inner xsep=2pt, minimum height=0.42cm, font=\figlabelfont\bfseries},
  msg/.style={-{Latex[length=1.4mm]}, semithick},
  stepno/.style={circle, draw, fill=white, inner sep=0.5pt, font=\figdetailfont\bfseries},
  tun/.style={{Latex[length=1.4mm]}-{Latex[length=1.4mm]}, very thick, blue!60!black},
]
  \def\xUE{0}\def\xDU{1.3}\def\xCP{3.6}\def\xUP{6.0}\def\xAMF{6.9}\def\xUPF{7.5}
  \def\ybot{-6.74}
  \useasboundingbox (-0.5,0.35) rectangle (8.0,\ybot);

  \foreach \x/\n in {\xUE/{UE}, \xDU/{DU}, \xCP/{CU-CP}, \xAMF/{AMF}}{
    \node[lane] at (\x,0) {\n};
    \draw[gray!60, dashed] (\x,-0.21) -- (\x,\ybot);
  }
  \node[lane] at (\xUP,-2.14) {CU-UP};
  \draw[gray!60, dashed] (\xUP,-2.35) -- (\xUP,\ybot);
  \node[lane] at (\xUPF,-5.09) {UPF};
  \draw[gray!60, dashed] (\xUPF,-5.30) -- (\xUPF,\ybot);

  \draw[msg] (\xUE,-0.69) -- node[above=-0.5pt] {RRC connection setup} (\xCP,-0.69);
  \node[stepno] at (\xUE,-0.69) {1};
  \draw[msg] (\xCP,-0.89) -- node[above=-0.5pt] {Initial UE Message} (\xAMF,-0.89);
  \node[stepno] at (\xCP,-0.89) {2};

  \newcommand{\msgline}[6]{%
    \draw[msg] (#3,#2) -- node[above=-0.5pt] {#5} node[below=-0.5pt] {\textit{#6}} (#4,#2);
    \node[stepno] at (#3,#2) {#1};
  }

  \msgline{3}{-1.39}{\xAMF}{\xCP}{Initial Context Setup Req.}{UL N3 endp.\ (UPF), $K_{\text{gNB}}$}
  \msgline{4}{-2.89}{\xCP}{\xUP}{Bearer Context Setup Req.}{UL N3 endp., UP keys}
  \msgline{5}{-3.69}{\xUP}{\xCP}{Bearer Context Setup Resp.}{DL N3, UL F1-U endp.}
  \msgline{6}{-4.04}{\xCP}{\xDU}{UE Context Setup Req.}{UL F1-U endp.\ (CU-UP)}
  \msgline{7}{-4.79}{\xDU}{\xCP}{UE Context Setup Resp.}{DL F1-U endp.\ (DU)}
  \msgline{8}{-5.14}{\xCP}{\xUP}{Bearer Context Mod.\ Req.}{DL F1-U endp.\ (DU)}
  \msgline{9}{-5.89}{\xCP}{\xAMF}{Initial Context Setup Resp.}{DL N3 endpoint (CU-UP)}

  \draw[tun] (\xDU,-6.34) -- node[below=0pt,text=blue!60!black] {GTP-U (F1-U)} (\xUP,-6.34);
  \draw[tun] (\xUP,-6.34) -- node[below=0pt,text=blue!60!black] {GTP-U (N3)} (\xUPF,-6.34);
\end{tikzpicture}%
}
\caption{Simplified user-plane path establishment~\cite[\S8.9.1]{ts38401}. The \ac{du} and \ac{cuup} rely on the \ac{cucp} to convey the F1-U endpoint allocated by the peer.}
\label{fig:up-setup}
\end{figure}

A \ac{pdu} session is the logical connection that carries a \ac{ue}'s user data to the data network through the \ac{upf}.
Its user-plane path is set up when the \ac{ue} first connects and  includes two \ac{gtpu} tunnels carrying data from the RAN's \ac{du} to the core network's \ac{upf} (cf. Fig.~\ref{fig:ran-overview}).
Fig.~\ref{fig:up-setup} depicts this setup in a simplified form~\cite{ts38401}.
The \ac{ue} first completes the RRC connection setup through the \ac{cucp}~\designstep{1}. The \ac{cucp} registers the \ac{ue} with the core in an Initial UE Message~\designstep{2}.
The core then provides the uplink endpoint of the \ac{upf} and the base key $K_{\text{gNB}}$ to the \ac{cucp}~\designstep{3}. The \ac{cucp} forwards the endpoint to the \ac{cuup} in a Bearer Context Setup over E1 together with the user-plane keys it derives from $K_{\text{gNB}}$~\designstep{4}~\cite{ts33501,ts37483}.
The \ac{cuup} returns its own downlink endpoint toward the core and its uplink F1-U endpoint toward the \ac{du}~\designstep{5}.
The \ac{cucp} passes the uplink F1-U endpoint to the \ac{du} in a UE Context Setup over F1-C~\designstep{6}. The \ac{du} responds with its own downlink F1-U endpoint~\designstep{7}~\cite{ts38473}.
The \ac{cucp} then relays this endpoint to the \ac{cuup} in a Bearer Context Modification over E1~\designstep{8} and reports the \ac{cuup}'s downlink endpoint to the core~\designstep{9}.
Each endpoint consists of a transport address and a \ac{teid}. After the \ac{cucp} relays both endpoints, the \ac{du} and the \ac{cuup} establish the F1-U \ac{gtpu} tunnel without exchanging their endpoints directly~\cite{ts29281}.
The \ac{cucp} therefore conveys each peer's F1-U tunnel endpoint to the other and supplies the \ac{cuup} with the keys used to protect user traffic at the \ac{pdcp} layer.
To protect these critical procedures, 3GPP specifies several security controls for the \ac{ran}.

\subsection{Security in NG-RAN}
\label{sec:bg-security}
The 5G specification requires implementations to \emph{support} transport protection (via \acs{ipsec} and DTLS) on F1-C and E1, but leaves its actual \emph{use} to operators~\cite[\S9.8.2, \S9.8.3]{ts33501}.
These protections authenticate peers and secure traffic in transit, but do not prevent a compromised endpoint from abusing its legitimate signaling.
Operators can also subdivide their networks at their discretion under 3GPP TS~33.210, which leaves control/user plane segmentation completely unspecified~\cite[\S4.1,\S4.3]{ts33210}.
IPsec and DTLS alone do not enforce this separation.
An additional certificate allowlist is required to restrict tunnel access to approved user-plane peers and exclude the \ac{cucp}, even if it has valid credentials.
We later show how a compromised \ac{cucp} can seize control of the user plane without these restrictions.

\section{Related Work}
\label{sec:related}

We highlight the limited attention E1 and F1-C security has received by reviewing prior work on 5G interface security~(\S\ref{sec:related-interfaces}), before turning to user-plane attacks~(\S\ref{sec:related-up}) to contextualize our central finding that a compromised \ac{cucp} can gain control over user traffic.

\subsection{Security of Cellular Interfaces}
\label{sec:related-interfaces}

Practical research has approached the security of cellular interfaces in two ways as summarized per interface in Table~\ref{tab:related}.
The \emph{first line} applies fuzzing to interfaces to uncover implementation flaws.
Examples include N2 between the RAN and the core~\cite{bennett2024ransacked}, O-RAN's E2~\cite{yang2024oranalyst,benita2026oranclaw}, and the \ac{rrc} and \ac{nas} implementations of the Uu~\cite{potnuru2021berserker,park2022doltest,garbelini20255ghoul}.

The \emph{second line} of work examines attacks on cellular interfaces.
In O-RAN, researchers have demonstrated \ac{mitm} attacks and policy tampering on A1~\cite{tiberti2022impact,thimmaraju2024security}, as well as \ac{mitm} attacks~\cite{kim2024simulation}, \ac{dos}~\cite{klement2025endless,soltani2023poisoning}, and attacks involving malicious xApps~\cite{hung2024security} on E2.
Other work uses Y1-exposed analytics to guide jamming~\cite{ganiyu2025jamming}.
On Uu, attackers overshadow radio transmissions~\cite{yang2019hiding,erni2022adaptover}, while on Xn, an attack on handover between \acp{gnb} breaks forward security~\cite{sivaraman20235g}.
Within the \ac{5gc}, studies of the service-based interfaces (SBI) show how compromised network functions can misuse service tokens~\cite{chen2025cross}, excessive privileges~\cite{thorn20245gac}, implicit trust~\cite{lin2026understanding}, and weaknesses in access control~\cite{akon2023formal,akon2025control}.
On N4, flooding PFCP signaling can deny service to users~\cite{amponis2022threatening}.
On the interconnect between operators, a compromised but authorized endpoint can misuse signaling to locate subscribers~\cite{holtmanns2016user,decarvalhomacedo2023attacks}.

The studies closest to our work examine F1 (cf.\ Table~\ref{tab:related}).
Tan et al.~\cite{tan2025automated} use model-based fuzzing to find implementation bugs, including crashes on unexpected inputs, while Baguer et al.~\cite{baguer2024attacking} show that F1-C delay or packet loss can prevent \acp{ue} from attaching.
Lastly, Tan et al.~\cite{tan2026dfault} identify inconsistent control-plane states arising from overlapping NGAP and F1AP procedures and analyze how a malicious \ac{ue} could trigger them.
These studies leave open what an authorized F1-C endpoint can achieve through legitimate signaling, and E1 remains unexamined.
We address this gap through a systematic STRIDE analysis of every E1 and F1-C procedure in which the \ac{cucp} participates, under a compromised \ac{cucp}.

\begin{table}[b]
  \caption{Prior work shows the limited research on E1 and F1.}
  \label{tab:related}\centering\footnotesize
  \begin{tabular}{@{}l l l@{}}
  \toprule
  \textbf{Interface} & \textbf{Attacking} & \textbf{Fuzzing}\\
  \midrule
  Uu  & \cite{rupprecht2019breaking,rupprecht2020imp4gt}$^{\dagger}$, \cite{erni2022adaptover,yang2019hiding} & \cite{potnuru2021berserker,park2022doltest,garbelini20255ghoul}\\
  A1   & \cite{tiberti2022impact,thimmaraju2024security} & ---\\
  E2   & \cite{kim2024simulation,hung2024security,klement2025endless,soltani2023poisoning} & \cite{yang2024oranalyst,benita2026oranclaw}\\
  Y1   & \cite{ganiyu2025jamming} & ---\\
  Xn   & \cite{sivaraman20235g} & ---\\
  N2   & \cite{tan2026dfault} & \cite{bennett2024ransacked}\\
  N3 & \cite{shaik2025uncovering,zhang2025invade}$^{\dagger}$ & ---\\
  N4   & \cite{amponis2022threatening} & ---\\
  SBI  & \cite{chen2025cross,thorn20245gac,lin2026understanding,akon2023formal,akon2025control} & ---\\
  Interconnect & \cite{holtmanns2016user,decarvalhomacedo2023attacks} & ---\\
  F1 & \cite{baguer2024attacking,tan2026dfault}, \textbf{This work}$^{\dagger}$ & \cite{tan2025automated}\\
  E1   & \textbf{This work}$^{\dagger}$ & ---\\
  \bottomrule
  \end{tabular}
  \\[2pt]
  {\scriptsize $^{\dagger}$User-plane compromise}
  \end{table}

\subsection{User-Plane Compromise}
\label{sec:related-up}

Beyond individual interfaces, a prominent line of work targets the user plane directly, since compromising it gives access to user traffic, enabling attacks such as traffic interception and redirection.

The aLTEr attack uses a malicious relay on the LTE radio link and exploits missing user-plane integrity protection to manipulate encrypted traffic and redirect DNS requests~\cite{rupprecht2019breaking}, while its IMP4GT extension builds on the same weakness to impersonate the victim toward the network and vice versa~\cite{rupprecht2020imp4gt}.
In 5G, Shaik et al.~\cite{shaik2025uncovering} exploit insufficient forwarding isolation at the \ac{upf} and unauthenticated \ac{gnb} registration at the \ac{amf} to connect an attacker-operated \ac{gnb} through a malicious \ac{ue}, enabling interception of traffic from victims attracted to it.
Finally, Zhang et al.~\cite{zhang2025invade} identify exposed GTP interfaces and demonstrate remote hijacking of 4G downlink traffic, as well as packet injection into a 5G \ac{upf}.
In contrast, we show that a compromised \ac{cucp} can intercept and modify user traffic in both directions through its legitimate E1 and F1-C procedures alone, without relying on missing integrity protection, \ac{upf} forwarding weaknesses, or exposed GTP interfaces.

\section{Threat Model}
\label{sec:threat-model}
We focus on the E1 and F1-C interfaces under a compromised \ac{cucp} as shown in Fig.~\ref{fig:ran-overview}.
Through these interfaces, the \ac{cucp} determines where user-plane tunnels terminate and which keys protect their traffic, despite not carrying the user traffic itself (\S\ref{sec:bg-uppath}).

\subsection{Compromise and Deployment Assumptions}
\label{sec:disc-realism}

Among the \ac{ran} components, we assume the \ac{cucp} is compromised, as we consider it the most likely to be hosted in a centralized cloud~\cite{michaelides2026evaluation}.
On shared cloud infrastructure, the \ac{cucp} is exposed to potential workload isolation failures~\cite{enisa2022nfv,melette2022telcocloud}.
We further assume \acs{ipsec} or \acs{dtls} protects E1 and F1-C and is not compromised, to show that transport protection alone does not prevent our attacks.
For the user-plane attacks, we additionally assume no plane segmentation, so the \ac{cucp} can use its legitimate credentials (e.g., its certificate) to reach the F1-U endpoints of the \ac{du} and \ac{cuup} and establish its own security associations with them.
We back the realism of these assumptions in \S\ref{sec:transferability}, drawing on documented cloud isolation failures, the optional and rarely used 5G security controls, and expert input.

\subsection{Attacker Capabilities}
\label{sec:tm-adversary}\label{sec:tm-limits}

In control of the \ac{cucp}, the attacker holds the position of a legitimate, authenticated endpoint of E1 and F1-C and observes all their signaling in plaintext, since transport security terminates at this endpoint.
It can initiate and answer every E1AP and F1AP procedure in which the \ac{cucp} participates, control when and how often to invoke them, retain state across them, and combine procedures on both interfaces within a single attack.
Because the \ac{cucp} establishes the security context of the served \acp{ue}, the attacker also holds the key material it provisions to the \ac{cuup} for user-plane protection.
Having compromised the host, the attacker can further run its own code alongside the network function, such as a GTP-U endpoint that terminates F1-U tunnels.

We restrict the attacker to specification-conformant messages with valid information-element values, so it can only choose which procedures to invoke, when, and with which values.
By restricting the attacker in this way, we ensure that our findings stem from the specification itself rather than from implementation-specific flaws, such as those uncovered by fuzzing~(cf.~\S\ref{sec:related}).
The misused procedures thus exist in every 3GPP-compliant implementation, whereas whether an attack succeeds and how severe it is depends on the receiving implementation and on deployment safeguards, such as resource limits and network segmentation.
Lastly, although the \ac{cucp} also terminates N2, we exclude it from our analysis to focus on the intra-RAN interfaces.
\begin{table}[b]
\caption{STRIDE findings span E1 and F1-C.}
\label{tab:stride-stats}\centering\footnotesize
\begin{tabular}{@{}l r r r r r r@{}}
\toprule
\textbf{Interface} & \textbf{S} & \textbf{T} & \textbf{R} & \textbf{I} & \textbf{D} & \textbf{E}\\
\midrule
F1-C & 6 & 3 & 2 & 12 & 26 & 2\\
E1 & 4 & 4 & 4 & 5 & 20 & 4\\
\bottomrule
\end{tabular}
\end{table}

\section{STRIDE Analysis of E1 and F1-C}
\label{sec:e1f1}

To investigate the potential impact of the attacker we just defined, we use STRIDE, a threat-modeling framework developed by Microsoft~\cite{hernan2006uncover}.
It classifies threats as spoofing, tampering, repudiation, information disclosure, denial of service, and elevation of privilege, and has also been applied to 5G by prior work~\cite{sattar2021stride,granata2023automated}.

We analyze every \ac{e1ap} and \ac{f1ap} procedure in which the \ac{cucp} participates~\cite{ts37483,ts38473}.
For each procedure, we determine which messages and information elements the \ac{cucp} controls under our threat model (\S\ref{sec:tm-limits}), and which security properties of the other components it can violate by misusing them.
We count each combination of a procedure and a violated STRIDE category as one finding when malicious use of the procedure harms the security of another component or \ac{ue}, including through functions the \ac{cucp} is authorized to invoke.
We exclude observations inherent to its legitimate role, such as viewing control-plane data it already has access to.
For chained attacks, we attribute the resulting STRIDE categories to every enabling procedure and count these assignments separately.
The total number of findings is the sum of these procedure-category assignments across all assessed procedures.

While systematic, our analysis is not exhaustive, and we cannot guarantee that it uncovers every finding.
Of the procedures we examined, 50 yielded at least one STRIDE finding (30 on F1-C and 20 on E1). 
Together, these procedures accounted for 92 findings, with 51 on F1-C and 41 on E1.
Table~\ref{tab:stride-stats} shows the breakdown by STRIDE category, with \ac{dos} dominating on both interfaces.
A detailed enumeration is given in Appendix~\ref{app:stride}, together with the rationale for every finding in our repository~\repourl.
In this paper, we group the findings into two categories that differ in threat-model assumptions and impact:

\textit{{1. Denying service.}}
This capability relies on the \ac{cucp}'s control-plane authority alone and assumes nothing beyond its compromise.
Although \ac{dos} is inherent to compromise of a component governing contexts and bearers, our analysis shows how pervasive it is, as 46 of the 50 procedures with findings can be misused to disrupt user-plane service.
This is because almost any procedure that establishes, modifies, or releases the contexts and bearers that carry or regulate user traffic can also be misused to release, exhaust, or misconfigure that state.
Most of them require only a single procedure, providing many ways to deny service to a single \ac{ue} or an entire cell.

\begin{figure}[t]
\centering
\resizebox{\columnwidth}{!}{%
\begin{tikzpicture}[
  font=\figdetailfont,
  lane/.style={draw, rounded corners=1pt, fill=gray!12, minimum width=0.78cm,
               inner xsep=2pt, minimum height=0.42cm, font=\figlabelfont\bfseries},
  clane/.style={draw=red!55!black, rounded corners=1pt, fill=red!12, minimum width=0.78cm,
               inner xsep=2pt, minimum height=0.42cm, font=\figlabelfont\bfseries},
  amsg/.style={-{Latex[length=1.4mm]}, semithick, red!70!black},
  rmsg/.style={-{Latex[length=1.4mm]}, semithick, dashed, gray!55!black},
  astep/.style={circle, draw=red!70!black, fill=red!10, inner sep=0.5pt, font=\figdetailfont\bfseries},
  tag/.style={font=\figlabelfont\bfseries, text=black, anchor=west},
  sep/.style={gray!45, thin, dashed},
  loopbox/.style={draw=black, dashed, rounded corners=1pt},
  crash/.style={black, line width=1pt},
]
  \def\xUE{-0.1}\def\xDU{2}\def\xCP{4.5}\def\xUP{6.5}
  \def\xtag{-0.9}\def\xL{-1.0}\def\xR{7.4}
  \def\ybot{-3.39}
  \useasboundingbox (-1.0,0.35) rectangle (7.5,\ybot);
  \foreach \x/\n in {\xUE/{UE}, \xDU/{DU}, \xCP/{CU-CP}}{
    \node[lane] at (\x,0) {\n};
    \draw[gray!60, dashed] (\x,-0.21) -- (\x,\ybot);
  }
  \node[clane] at (\xCP,0) {CU-CP};
  \node[lane] at (\xUP,0) {CU-UP};
  \draw[gray!60, dashed] (\xUP,-0.21) -- (\xUP,-3.15);

  \newcommand{\amsgline}[5]{%
    \draw[amsg] (#2,#1) -- node[above=-0.5pt,text=red!70!black]{#4}
      node[below=-0.5pt,text=red!70!black]{\textit{#5}} (#3,#1);}
  \newcommand{\rmsgline}[5]{%
    \draw[rmsg] (#2,#1) -- node[above=-0.5pt,text=gray!55!black]{#4}
      node[below=-0.5pt,text=gray!55!black]{\textit{#5}} (#3,#1);}
  \newcommand{\xcross}[2]{%
    \draw[crash] (#1-0.1,#2+0.1) -- (#1+0.1,#2-0.1);
    \draw[crash] (#1-0.1,#2-0.1) -- (#1+0.1,#2+0.1);}
  \newcommand{\brokenlink}[4]{%
    \draw[gray!55!black, dashed] (#1,#3) -- (#2,#3);
    \coordinate (bm) at ($(#1,#3)!0.5!(#2,#3)$);
    \draw[gray!55!black, line width=0.7pt] ($(bm)+(-0.07,0.08)$) -- ($(bm)+(0.07,-0.08)$);
    \draw[gray!55!black, line width=0.7pt] ($(bm)+(-0.07,-0.08)$) -- ($(bm)+(0.07,0.08)$);
    \node[below=0pt, text=gray!55!black, font=\figdetailfont\itshape] at (bm) {#4};}

  \node[tag] at (\xtag,-0.85) {(a)};
  \amsgline{-0.65}{\xCP}{\xDU}{UE Context Release}{specifies a single UE}
  \node[astep] at (\xCP,-0.65) {1a};
  \brokenlink{\xDU}{\xUE}{-0.87}{radio-link failure}

  \draw[sep] (\xL,-1.25) -- (\xR,-1.25);

  \node[tag] at (\xtag,-1.8) {(b)};
  \amsgline{-1.6}{\xCP}{\xDU}{Reset}{releases all UE contexts}
  \node[astep] at (\xCP,-1.6) {1b};
  \brokenlink{\xDU}{\xUE}{-1.82}{radio-link failure}

  \draw[sep] (\xL,-2.20) -- (\xR,-2.20);

  \node[tag] at (\xtag,-2.75) {(c)};
  \node[text=red!70!black] at (5.5,-2.38) {Bearer Context Setup};
  \draw[amsg] (\xCP,-2.6) -- (\xUP,-2.6);
  \node[astep] at (\xCP,-2.6) {1c};
  \node[loopbox, fit={(\xCP,-2.6) (\xUP,-2.6)}, inner sep=3pt] (lb) {};
  \node[below=-1pt of lb, text=black, font=\figdetailfont\itshape] {repeat};
  \brokenlink{\xDU}{\xUP}{-3.05}{GTP-U (F1-U) broken}
  \xcross{\xUP}{-3.05}
  \node[anchor=north, text=black, font=\figdetailfont\bfseries] at (\xUP,-3.12) {CU-UP crashes};
\end{tikzpicture}%
}
\caption{A single legitimate message is enough for a compromised \ac{cucp} to deny service to \acp{ue}.
The three variants differ in scope and underlying mechanism.}
\label{fig:attack-dos}
\end{figure}

\textit{2. Seizing the user plane.}
This capability additionally assumes the absence of control/user plane segmentation~(\S\ref{sec:disc-realism}).
Unlike \ac{dos}, the severe violations, namely spoofing, tampering, repudiation, and elevation of privilege, do not spread across the interfaces.
They concentrate on the procedures controlling the user-plane tunnels, i.e., the UE context and bearer context procedures, which our enumeration marks across all six categories (Table~\ref{tab:cucp-core} in Appendix~\ref{app:stride}).
Crucially, none of these procedures enables the complete set of violations on its own.
Only by chaining them can the compromised \ac{cucp} cross the control/user plane boundary and effectively act as a \ac{mitm}.
As it controls the tunnel setup of every served \ac{ue}, this lets the attacker read, inject, and modify the traffic of the whole cell.

We next present concrete attacks illustrating these two capabilities.
In the attack diagrams (Figs.~\ref{fig:attack-dos},~\ref{fig:attack-relay}, and~\ref{fig:attack-u2n}), circled numbers mark the attack steps referenced in the text and red arrows mark attacker-induced deviations from normal operation.

\subsection{Denying Service}
\label{sec:atk-reset}

Even without access to the user-plane endpoints, a compromised \ac{cucp} can still deny service and degrade the availability of the network, the security aspect operators typically regard as most important~\cite{michaelides2025assessing}.
We present three representative mechanisms (Fig.~\ref{fig:attack-dos}) that vary in their impact, from a single \ac{ue} to an entire cell, in the procedure they misuse, and in the trace they leave, which later lets us investigate how detectable each one is in our testbed (\S\ref{sec:eval}).

\textit{DS1. Targeted DoS via UE Context Release (Fig.~\ref{fig:attack-dos}a):}
The UE Context Release procedure terminates a \ac{ue}'s context and releases its associated resources~\cite[\S8.3.3]{ts38473}.
A compromised \ac{cucp} misuses this by invoking the UE Context Release ~\designstep{1a} to release a chosen \ac{ue}'s context, so the targeted \ac{ue} must re-establish its context before communication can resume. 
It affects one \ac{ue} per invocation, which makes it a targeted and far less visible \ac{dos}, as releasing a \ac{ue} context is part of the normal \ac{ue} lifecycle.

\textit{DS2. Cell-wide DoS via F1 Reset (Fig.~\ref{fig:attack-dos}b):}
The F1 Reset exists for recovery, letting a node ask its peer to re-initialize the \ac{ue} contexts after a failure, a specified set or all of them~\cite[\S8.2.1]{ts38473}.
A compromised \ac{cucp} misuses it by issuing a Reset~\designstep{1b} that clears all F1AP \ac{ue} contexts and their associated F1 connections across the interface, so the \ac{du} releases the F1 and radio resources of every \ac{ue} and the whole cell loses service, without the \acp{ue} being notified.

\textit{DS3. Cell-wide DoS via CU-UP Resource Exhaustion (Fig.~\ref{fig:attack-dos}c):}\label{sec:atk-exhaust}
The Bearer Context Setup procedure makes the \ac{cuup} allocate protocol entities, bearers, and tunnel endpoints~\cite[\S8.3.1]{ts37483}.
A compromised \ac{cucp} misuses this by repeatedly issuing Bearer Context Setup requests~\designstep{1c} for bearers that serve no real \ac{ue}.
Without effective resource limits, these requests can exhaust memory, prevent legitimate bearer establishment, and crash the \ac{cuup}.
As the outage builds up gradually, the attacker cannot time the crash.

Other \ac{dos} mechanisms include black-holing traffic through tunnel-endpoint misconfiguration, installing mismatched security keys, and suspending bearer contexts.
These can disrupt user traffic without releasing the \ac{ue} context (cf.~Table~\ref{tab:impl-attacks}).

\subsection{Seizing the User Plane}
\label{sec:atk-relay}
\begin{figure}[t]
\centering
\resizebox{\columnwidth}{!}{%
\begin{tikzpicture}[
  font=\figdetailfont,
  lane/.style={draw, rounded corners=1pt, fill=gray!12, minimum width=0.78cm,
               inner xsep=2pt, minimum height=0.42cm, font=\figlabelfont\bfseries},
  clane/.style={draw=red!55!black, rounded corners=1pt, fill=red!12, minimum width=0.78cm,
               inner xsep=2pt, minimum height=0.42cm, font=\figlabelfont\bfseries},
  msg/.style={-{Latex[length=1.4mm]}, semithick},
  amsg/.style={-{Latex[length=1.4mm]}, semithick, red!70!black},
  astep/.style={circle, draw=red!70!black, fill=red!10, inner sep=0.5pt, font=\figdetailfont\bfseries},
  tun/.style={{Latex[length=1.4mm]}-{Latex[length=1.4mm]}, very thick, blue!60!black},
  atun/.style={{Latex[length=1.4mm]}-{Latex[length=1.4mm]}, very thick, red},
  mitm/.style={draw=red!70!black, fill=red!10, rounded corners=1pt, inner sep=1.5pt,
               font=\figdetailfont\bfseries, text=red!70!black},
]
  \def\xDU{0}\def\xCP{2.6}\def\xUP{5.2}\def\xAMF{6.4}\def\xUPF{7.5}
  \def\ybot{-3.25}
  \useasboundingbox (-0.5,0.35) rectangle (8.0,\ybot);

  \foreach \x/\n in {\xDU/{DU}, \xCP/{CU-CP}, \xUP/{CU-UP}, \xAMF/{AMF}, \xUPF/{UPF}}{
    \node[lane] at (\x,0) {\n};
    \draw[gray!60, dashed] (\x,-0.21) -- (\x,\ybot);
  }
  \node[clane] at (\xCP,0) {CU-CP};

  \newcommand{\msgline}[5]{%
    \draw[msg] (#2,#1) -- node[above=-0.5pt] {#4} node[below=-0.5pt] {\textit{#5}} (#3,#1);}
  \newcommand{\amsgline}[5]{%
    \draw[amsg] (#2,#1) -- node[above=-0.5pt,text=red!70!black] {#4} node[below=-0.5pt,text=red!70!black] {\textit{#5}} (#3,#1);}

  \amsgline{-0.65}{\xCP}{\xDU}{UE Context Setup Req.}{UL F1-U endp.\ (CU-CP)}
  \node[astep] at (\xCP,-0.65) {1};
  \msgline{-1.4}{\xDU}{\xCP}{UE Context Setup Resp.}{DL F1-U endp.\ (DU)}
  \amsgline{-1.7}{\xCP}{\xUP}{Bearer Context Mod.\ Req.}{DL F1-U endp.\ (CU-CP)}
  \node[astep] at (\xCP,-1.7) {2};
  \msgline{-2.45}{\xCP}{\xAMF}{Initial Context Setup Resp.}{DL N3 endpoint (CU-UP)}

  \node[mitm] (mitm) at (\xCP,-2.95) {MitM};
  \node[astep, anchor=east] (s3l) at (mitm.west) {3};
  \node[astep, anchor=west] (s3r) at (mitm.east) {3};
  \draw[tun] (\xDU,-2.95) -- node[below=0pt,text=blue!60!black] {GTP-U (F1-U)} (s3l.west);
  \draw[tun] (s3r.east) -- node[below=0pt,text=blue!60!black] {GTP-U (F1-U)} (\xUP,-2.95);
  \draw[tun] (\xUP,-2.95) -- node[below=0pt,text=blue!60!black] {GTP-U (N3)} (\xUPF,-2.95);
\end{tikzpicture}%
}
\caption{%
By substituting its own F1-U tunnel endpoints into two legitimate messages, a malicious \ac{cucp} inserts itself as a \ac{mitm} on the user plane and seizes full control of it, even when \ac{pdcp} ciphering and integrity protection are enabled (subset of the initial \ac{ue} access procedure in Fig.~\ref{fig:up-setup}).}
\label{fig:attack-relay}
\end{figure}
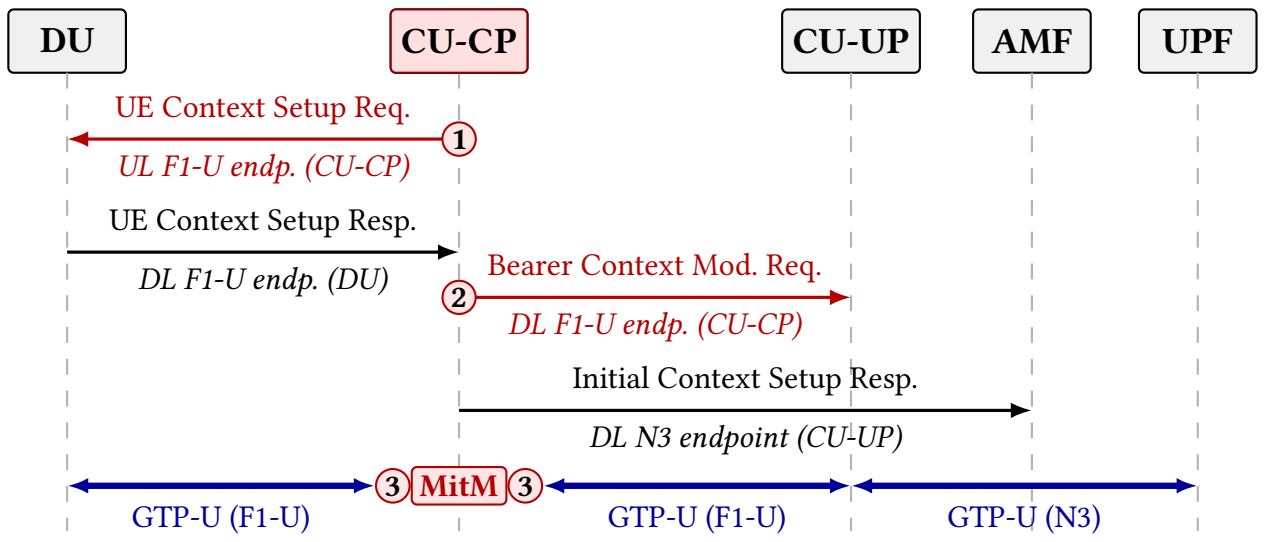

Without segmentation between the two planes, the \ac{du} and \ac{cuup} accept the compromised \ac{cucp} as a legitimate user-plane peer, so even with transport protection enabled, it can reach their F1-U endpoints and establish its own security associations using its legitimate credentials.
It then exploits its authority over the tunnel endpoints and user-plane keys during \ac{pdu} session setup (\S\ref{sec:bg-uppath}) to redirect the F1-U tunnels to itself, chaining procedures to insert itself as a \ac{mitm} (Fig.~\ref{fig:attack-relay}).

\textit{1. Diverting the user plane:}
Each F1-U endpoint is a \ac{gtpu} tunnel endpoint, i.e., a transport address and a \ac{teid}, that the \ac{cucp} relays between the \ac{du} and the \ac{cuup} during setup.
First, to redirect the uplink~\designstep{1}, the \ac{cucp} saves the \ac{cuup}'s real uplink endpoint and substitutes its own in the \emph{F1 UE Context Setup}~\cite[\S8.3.1]{ts38473} it sends to the \ac{du}, so the \ac{du} now sends the uplink to the \ac{cucp}, which forwards it on to the \ac{cuup}.
Second, to redirect the downlink~\designstep{2}, it saves the \ac{du}'s real downlink endpoint and substitutes its own in the \emph{E1 Bearer Context Modification}~\cite[\S8.3.2]{ts37483} it sends to the \ac{cuup}, so the \ac{cuup} now sends the downlink to the \ac{cucp}, which forwards it on to the \ac{du}.
With both directions redirected, the \ac{du} and the \ac{cuup} exchange all F1-U traffic for the affected bearer through the \ac{cucp}.
Effective segmentation would prevent this diversion by blocking F1-U connectivity to the \ac{cucp} or by rejecting it as a user-plane peer even if it presents a valid certificate~(\S\ref{sec:bg-security}).

\textit{2. Circumventing PDCP security:}
Diverting the tunnels suffices when the user plane is unprotected, but if \ac{pdcp} security is in place between the \ac{ue} and the \ac{cuup}, the \ac{cucp} must additionally bypass it~\designstep{3}, which it can because it establishes that security in the first place.
It derives the user-plane keys from the base key $K_{\text{gNB}}$ it receives from the core and the algorithms it selects, provisioning them to the \ac{cuup} over E1 (Fig.~\ref{fig:up-setup}), and it knows the remaining ciphering inputs, the bearer identity, the direction, and the \ac{pdcp} COUNT (which it can recover from the relayed packets~\cite{ts33501}).
It can therefore decrypt, modify, and re-encrypt each packet with a valid integrity tag and, by keeping separate COUNT values toward the \ac{du} and the \ac{cuup}, inject its own packets, attributed to the \ac{ue}, and drop traffic at will.
This lets the \ac{cucp} violate every STRIDE aspect on the user plane, reading (information disclosure), modifying (tampering), and dropping (denial of service) the victim's traffic, impersonating the \ac{du} or the \ac{cuup} (spoofing), having its injected traffic attributed to the \ac{ue} (repudiation), and acting far beyond its control-plane role (elevation of privilege).

\subsection{Further Findings}
\label{sec:atk-beyond}
Beyond these two capabilities, our analysis uncovers further attacks, which we only outline here (cf. Table~\ref{tab:impl-attacks} in Appendix~\ref{app:stride}).
First, the compromised \ac{cucp} can covertly exfiltrate sensitive data through \ac{rrc} messages, which we later use to transfer a victim's security context to an attacker-controlled device (\S\ref{sec:residual}), as well as through system information broadcast by the \ac{du} and trace reports exported to an attacker-controlled collector.
Further, by reassigning a victim's F1-U \acp{teid} to an attacker-controlled device, it can make the network charge the attacker's traffic to the victim's session, a charging fraud we also implement in our testbed.
Finally, it can misuse the warning-message procedures to broadcast fraudulent public warnings attributed to a trusted authority or suppress genuine ones, and tamper with the system information supplied to the \ac{du} to make \acp{ue} select the wrong operator.

\section{Validation in a Real 5G Testbed}
\label{sec:eval}

From our findings, we implement and validate 17 attacks across E1 and F1-C in an isolated 5G testbed built from open-source components (Table~\ref{tab:impl-attacks} in Appendix~\ref{app:stride}).
Our repository~\repourl describes all 17 attacks and provides video demonstrations for the five presented in detail in this paper (four in this section and one in \S\ref{sec:residual}).
In this section, we first describe our testbed and how we realize the malicious \ac{cucp}~(\S\ref{sec:eval-testbed}), before exemplarily discussing the four attacks we detailed in \S\ref{sec:e1f1}, three that deny service (\S\ref{sec:eval-results}) and one that seizes the user plane~(\S\ref{sec:eval-results-up}).

\subsection{Testbed and Implementation}
\label{sec:eval-testbed}

We use \texttt{Open5GS}~\cite{open5gs2026open5gs} (v2.7.6) as the \ac{5gc} and \texttt{OCUDU}~\cite{ocudu2026ocudu} (v26.04), a disaggregated \ac{ran} stack aligned with 3GPP Release~18.
Each network component runs in its own Docker container, interconnected through Docker bridges.
We capture traffic on these bridges to monitor the E1, F1-C, F1-U, N2, and N3 interfaces.
We deploy a single \ac{cucp}, \ac{cuup}, and \ac{du}, as none of the selected attacks target inter-\ac{du}, inter-\ac{cuup}, or inter-\ac{gnb} procedures.
We use a \ac{cots} Samsung Galaxy A14 smartphone connected through a USRP~B210 software-defined radio for single-\ac{ue} attacks, and virtual srsRAN \acp{ue} over ZMQ radio links for multi-\ac{ue} scenarios.
However, our attacks operate on E1 and F1-C and are independent of whether the radio interface is physical or simulated.
We disabled \acs{ipsec} and \acs{dtls} on the testbed interfaces to simplify packet capture and enable a proxy-based signaling modification on behalf of the compromised \ac{cucp}.
This preserves the signaling capabilities assumed in our threat model~(\S\ref{sec:disc-realism}).
As an authenticated endpoint of E1 and F1-C, the \ac{cucp} can read incoming messages in plaintext and modify its outgoing messages before transport protection is applied.
For the user-plane experiment, we enabled NEA2 ciphering and NIA2 integrity protection.

We realize the compromised \ac{cucp}'s capabilities in two ways, selecting the implementation according to the requirements of each attack.
For attacks that modify existing messages, we use an \acs{sctp} proxy to simplify implementation and avoid changes to the gNB stack.
The proxy terminates the associations between peers, parses E1AP and F1AP messages, and rewrites and re-injects them, with the specific manipulation selected at runtime.
For attacks requiring the injection of standalone control-plane messages, such as a Reset, we extend the OCUDU \ac{cucp} by registering each attack as a command in its existing console.
This allows us to reuse the stack's message encoding and internal state to initiate the malicious procedure within the running \ac{cucp}.
Both implementations operate through legitimate control-plane procedures and generate specification-conformant messages (\S\ref{sec:tm-limits}).

\begin{figure}[t]
\centering
\includegraphics[width=\columnwidth]{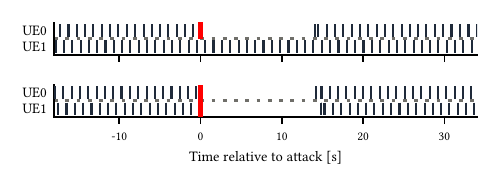}
\caption{A single \ac{ue} Context Release (top) cuts off only the targeted UE0, while a single F1 Reset (bottom) cuts off all connected \acp{ue}, each for about $14$~seconds until a radio-link failure forces them to reconnect.
Ticks mark the \acp{ue}' ICMP packets captured on N3, and the \textcolor{red}{red} bar marks the attack.}
\label{fig:res-resetdos}
\end{figure}

\subsection{Denying Service}
\label{sec:eval-results}
Although disruption is expected from a compromised \ac{cucp} (\S\ref{sec:atk-reset}), the three mechanisms differ in scope, detectability, and the procedure they misuse.
We evaluate their effects and the traces available to users and operators.
For the UE Context Release and F1 Reset experiments, we deploy two srs\acp{ue}, UE0 and UE1, that connect to the network and continuously ping \texttt{8.8.8.8}, and we recover their ICMP packets by monitoring the N3 interface.
We give the network time to stabilize before launching each attack.

\textit{DS1. Targeted DoS via UE Context Release:}
A \ac{ue} Context Release targets a single context and should therefore disrupt only the \ac{ue} associated with it.
During a \ac{ue} Context Release, the \ac{cucp} may optionally notify the \ac{ue} with an \ac{rrc} Release that its connection has ended, moving it to an idle state~\cite[\S8.3.3]{ts38473}.
To deploy the attack, we send a \ac{ue} Context Release from the \ac{cucp} to the \ac{du}, targeting UE0 and omitting the optional \ac{rrc} Release.
The N3 capture (Fig.~\ref{fig:res-resetdos}a) shows that only UE0 loses connectivity while UE1 remains unaffected.
Because the command carries no \ac{rrc} Release, UE0 is not notified that its connection has ended and initially attempts to recover it.
It eventually detects a radio-link failure once its transmissions go unscheduled and re-registers, resulting in approximately $14$~seconds of disruption per release.
Repeating the attack therefore sustains a targeted \ac{dos} against that \ac{ue} alone.

To assess detectability, from the operator's perspective, we inspect the \ac{du} logs, as the \ac{du} carries out the release and frees the resources, but since a \ac{ue} Context Release is a routine part of the \ac{ue} lifecycle, nothing appears suspicious.
For the user, the \ac{ue} loses connectivity, but as no \ac{rrc} Release accompanies it, it still shows a connection, and under a persistent attack it keeps indicating connectivity while no traffic flows.
Together, these make the attack particularly stealthy in our testbed, and only its persistence might raise suspicion.

\textit{DS2. Cell-wide DoS via F1 Reset:}
An F1 Reset extends the preceding disruption to all \acp{ue} served by the \ac{du} (\S\ref{sec:atk-reset}).
Contrary to a \ac{ue} Context Release, the Reset is non-UE-associated and does not notify the \acp{ue} with an \ac{rrc} Release~\cite[\S8.2.1]{ts38473}.
To deploy the attack, we send a single F1 Reset from the \ac{cucp} to the \ac{du}.
The N3 capture (Fig.~\ref{fig:res-resetdos}b) shows UE0 and UE1 losing connectivity at once.
As with the targeted release, because no \ac{rrc} Release reaches them, the \acp{ue} notice the loss only after a radio-link timeout, about $14.5$~seconds each.
Repeating the Reset therefore sustains a cell-wide \ac{dos}.
\begin{figure}[t]
\centering
\includegraphics[width=\columnwidth]{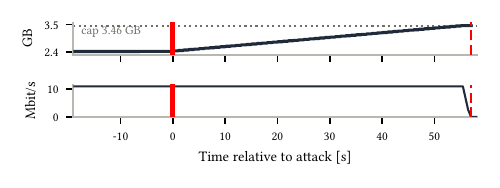}
\caption{Repeated Bearer Context Setups drive the \ac{cuup}'s memory (top) up until it crashes at its $3.46$~GB cap, while the F1-U throughput (bottom) holds steady until the crash, when all served \acp{ue} lose connectivity.
The two \textcolor{red}{red} lines mark the attack onset (solid) and the \ac{cuup} crash (dashed).}
\label{fig:res-exhaust}
\end{figure}

Detectability, however, differs, as the \ac{du} logs record the Reset and removal of all \ac{ue} contexts, and unlike a routine release, a Reset serves failure recovery and is unexpected without a corresponding failure, making the attack more conspicuous.
Operators can also cross-check other components for a failure that would justify the Reset.
For the user, it is again an unexplained loss of connection, making the two attacks indistinguishable.

\textit{DS3. Cell-wide DoS via CU-UP Resource Exhaustion:}
Each time the \ac{cucp} sends a Bearer Context Setup request, the \ac{cuup} allocates user-plane resources for the requested bearer, allowing repeated requests to exhaust its memory and crash the process (\S\ref{sec:atk-exhaust}).
To evaluate the attack, we establish a steady $10$~Mbps downlink UDP flow from a server behind the \ac{upf} to the \ac{cots} \ac{ue} using \texttt{iperf3}, while limiting the \ac{cuup} container to $3460$~MB, approximately $1$~GB above its idle footprint of $2400$~MB.
We then send one Bearer Context Setup request per second, each requesting a bearer that serves no actual \ac{ue}.
We monitor \ac{cuup} memory consumption and F1-U throughput.
As Fig.~\ref{fig:res-exhaust} shows, memory increases by approximately $18$~MB per request, as OCUDU never releases the allocated contexts.
Consequently, its available memory is exhausted after 57 requests, causing the \ac{cuup} to crash after roughly $57$~seconds, while the $10$~Mbps flow remains unaffected until the crash.
The specification does not bound the number of bearer contexts, so other implementations may instead reject new setups.

To assess detectability, we analyze the \ac{cuup} logs, which record the Bearer Context Setup requests.
In our implementation, these allocate bearers for non-existent \acp{ue}, which the operator could flag by cross-checking them against the active \ac{ue} contexts at the \ac{du}.
The \ac{cucp} could, however, circumvent this by allocating the extra resources to existing \acp{ue} instead.
For the user, the \ac{cuup} crash drops all service at once, once more an unexplained loss of connectivity with no indication of its cause.

Together, the three attacks show that a compromised \ac{cucp} can deny service at scales ranging from a single \ac{ue} to an entire cell.
The targeted release is stealthy, whereas the cell-wide Reset is conspicuous and easy to detect by cross-checking other components for a corresponding failure.
Yet, the attacker can regain stealth at cell scale through resource exhaustion, allocating the extra resources to legitimate \acp{ue} to resemble an ordinary fault.
Even then, attributing these outages to misuse requires logs at every component and cross-checks between them, e.g., to identify bearers allocated for non-existent \acp{ue}.

\subsection{Seizing the User Plane}
\label{sec:eval-results-up}

\begin{figure}[t]
\centering
\setlength{\fboxsep}{0pt}%
\begin{minipage}{0.49\columnwidth}\centering
\fbox{\includegraphics[width=\linewidth]{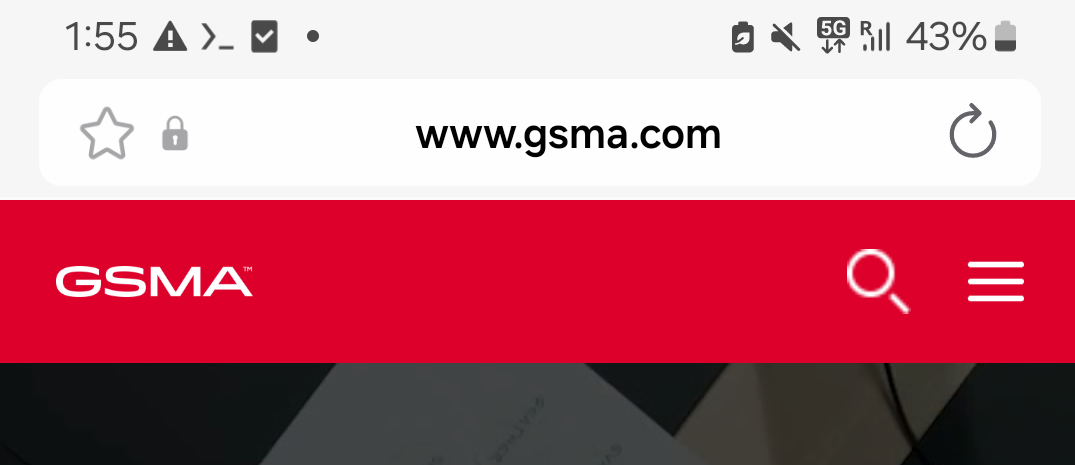}}\\[1pt]
{\figlabelfont (a) legitimate --- \texttt{gsma.com} over HTTPS}
\end{minipage}\hfill
\begin{minipage}{0.49\columnwidth}\centering
\fbox{\includegraphics[width=\linewidth]{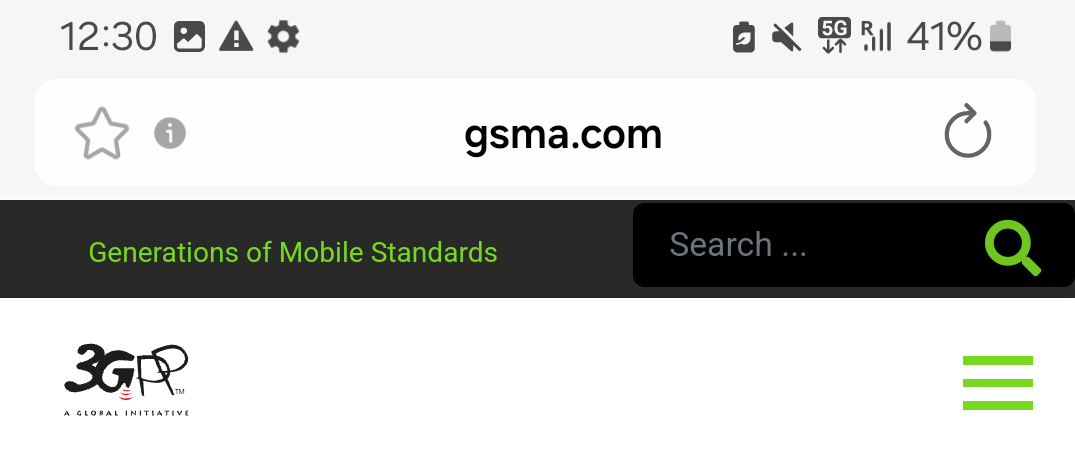}}\\[1pt]
{\figlabelfont (b) under attack --- \texttt{3gpp.org} over HTTP}
\end{minipage}
\caption{A compromised \acs{cucp} redirects the victim's web traffic to a malicious server.
Without the attack, the phone accesses \texttt{gsma.com} over HTTPS (a).
Under attack, it displays \texttt{3gpp.org} content over HTTP while the address bar retains \texttt{gsma.com}, but does not indicate a secure connection (b).}
\label{fig:res-mitm}
\end{figure}

To demonstrate the practical impact of seizing the user plane, we attack web browsing, an everyday activity used to access information and sensitive services, by redirecting user requests.
We deploy the Samsung \ac{cots} \ac{ue} as the victim, connected to our 5G network with NEA2 ciphering and NIA2 integrity protection enabled, accessing \texttt{gsma.com} normally over HTTPS (Fig.~\ref{fig:res-mitm}a).

\textit{1. Diverting the user plane:}
To deploy the attack, we send an F1 UE Context Setup and an E1 Bearer Context Modification that redirect the F1-U tunnels through the attacker-controlled datapath, establishing the \ac{cucp} as a \ac{mitm} (\S\ref{sec:atk-relay}).
Using the original session parameters, the compromised \ac{cucp} recomputes the user-plane keys from the security context and decrypts, modifies, and re-protects packets with NEA2 and NIA2.
However, the traffic is protected above the 5G stack by HTTP over TLS (HTTPS), so even with the user-plane keys the \ac{cucp} cannot modify it directly.

\textit{2. Downgrading HTTPS:}
We therefore first downgrade the connection to plain HTTP before the \ac{cucp} can alter or replace its content. 
To achieve this, the malicious \ac{cucp} intercepts and drops the TLS ClientHello that the phone sends to \texttt{gsma.com}, the first message that establishes the TLS session.
This prevents the HTTPS handshake from completing, and in our setup caused both tested browsers, Google Chrome and Samsung Internet, to fall back to plain HTTP for \texttt{gsma.com}.
It is worth noting that both browsers support \ac{hsts}, which in theory prevents such a downgrade.
In practice, however, it protects only hostnames with an active policy, either preloaded in the browser or set on an earlier visit, and these lists cover mainly popular domains and did not include \texttt{gsma.com}.

\textit{3. Redirecting to a malicious server:}
With TLS stripped, the \ac{cucp} can inspect and modify the unencrypted HTTP requests and responses.
It redirects the victim's HTTP traffic to an attacker-controlled server on the Internet by rewriting the destination IP address and recomputing the \ac{pdcp} integrity tag.
In our setup, the malicious server is a reverse proxy serving \texttt{3gpp.org} content.
The \ac{cucp} rewrites the response's source address and recomputes its integrity tag so that it appears to originate from the original server.
As Fig.~\ref{fig:res-mitm}b shows, the phone displays \texttt{3gpp.org} content while the address bar continues to show \texttt{gsma.com}, with the only visible indication being the loss of the browser's secure connection indicator.
This is our most severe finding.

For the operator, it remains undetectable in our setup, as the \ac{du} and \ac{cuup} logs record only legitimate procedures the \ac{cucp} is entitled to initiate, giving no indication of the traffic manipulation.
Operators could detect the diversion only by independently logging the F1-U tunnel addresses and \acp{teid} at both components throughout each session and checking them against the expected user-plane peers, which would expose endpoints pointing to the compromised \ac{cucp}.
For the user, the only trace is the lost secure-connection indicator noted above, which is easily overlooked.
We next discuss why our attacks are relevant for real-world deployments by establishing the realism of our threat model.

\section{Real-World Applicability}
\label{sec:transferability}
The impact of our attacks is critical for both operators and end users, as a compromised \ac{cucp} can readily violate the network's availability, which operators value most~\cite{michaelides2025assessing}, and, where the planes are not segmented, the integrity and confidentiality of user data along with the user's privacy.
Their applicability in practice rests on two preconditions, a compromised \ac{cucp} and, for seizing the user plane, a network that does not segment the two planes so the \ac{cucp} can reach the F1-U endpoints.
In \S\ref{sec:realism} we explain, through real-world incidents, how a cloud-hosted \ac{cucp} can be compromised, and in \S\ref{sec:transferability-sub} we draw on academic measurements and a deployment expert's assessment to show why networks without effective plane separation are a realistic case.

\subsection{Security of the Cloud Infrastructure}
\label{sec:realism}

The \ac{ran} is increasingly moving to cloud infrastructure, with cloud RAN projected to account for around 15--20\% of the RAN market by 2030~\cite{pongratz2026cloudranforecast}.
The \ac{cucp} is a natural candidate for centralization, as it handles only signaling, whereas the \ac{du} and \ac{cuup} that carry user-plane traffic are more likely to stay local to meet latency and data-sovereignty requirements~\cite{michaelides2026evaluation,michaelides2025secure,tr38806}.
Once the \ac{cucp} is one workload among many on shared infrastructure, compromising it largely reduces to compromising that infrastructure, for which the cloud-security literature documents several paths:

\textit{1. Escaping isolation:}
The most common way to compromise a workload on shared cloud infrastructure is to escape isolation, breaking out of a container to the host and reaching co-located workloads such as the \ac{cucp}.
Many real-world escapes show this is practical, from the \texttt{runc} vulnerability, where a malicious container overwrites the host \texttt{runc} binary to gain root~\cite{iwaniuk2019runc}, and the Leaky Vessels container breakouts~\cite{mcnamara2024leakyvessels}, to Azurescape, which broke out of an Azure Container Instances container and pivoted through the shared Kubernetes cluster to other tenants~\cite{avrahami2021finding}.
Most relevant to the \ac{ran}, the NVIDIA Container Toolkit escape reaches the GPU stack that \ac{ran} workloads increasingly share~\cite{wiz2024nvidia}.

These escapes are further underpinned by misconfigurations in the orchestration layer (e.g., Kubernetes), where a recent analysis of (O-)RAN stacks already found numerous critical misconfigurations~\cite{klement2024securing}.
In fact, a direct red-team assessment of 5G telcos and their cloud-native infrastructure regularly found Kubernetes configurations that enable container escapes by giving containers excessive privileges or access to host resources.
Some of these configurations appeared in a majority of the live deployments assessed.
Depending on the configuration, an escape could give an attacker access to other containers or even full control of the underlying host~\cite{melette2022telcocloud}. %

\textit{2. Leaked and insecure credentials:}
Apart from escaping isolation, an attacker could gain access through leaked or insecure credentials.
Specifically, ChaosDB exposed a flaw in a managed database service that let one tenant retrieve other customers' access keys and data~\cite{ohfeld2021chaosdb}, while misconfigured S3 storage buckets leak credentials and private data at scale~\cite{continella2018bucket}.

Apart from credential leaks, recent studies have also found insecure credentials in \ac{5gc} deployments.
Sajid reported weak host passwords alongside exposed secrets in a \ac{5gc} running in a public cloud~\cite{sajid2025cloudcore}, while Kohls found that, on an average day, 62 management portals of open-source \acp{5gc} were exposed to the Internet and another 47 were vulnerable, still accepting default credentials~\cite{kohls2025admin}. %
These findings illustrate how leaked or insecure credentials could expose cloud-hosted 5G infrastructure to unauthorized access.

\textit{3. Trusting the provider:}
Beneath these two avenues lies a more basic exposure, as outsourcing already extends the trust boundary to the provider itself, its personnel, and its own misconfigurations~\cite{kopsell2022open,shehab2025ocloud}.
Taken together, the growing deployment of 5G functions on shared cloud infrastructure and the many demonstrated paths to compromising it make a compromised \ac{cucp} a realistic threat.

\subsection{Security of Real-World 5G Deployments}
\label{sec:transferability-sub}
We now turn from cloud infrastructure to security within 5G networks.
As explained in \S\ref{sec:bg-security}, the specification leaves the use of interface protection and network subdivision to operators.
Optional controls often go unused, and deployed controls can suffer from implementation flaws and misconfigurations.

\textit{1. Unused controls, implementation flaws, and misconfigurations:}
Several studies of commercial 5G networks found that optional protections such as SUPI concealment and user-plane integrity protection often went unused~\cite{lasierra2023european,nie2022measuring,cui2023securitycontext}.
In LTE, the ReVoLTE study showed that VoLTE calls could be exposed to eavesdropping even with encryption enabled because an implementation flaw caused some commercial base stations to reuse encryption keystreams~\cite{rupprecht2020revolte}.
Similarly, Chlosta et al.\ showed how misconfigured security settings made subscriber impersonation possible in three of the twelve commercial LTE networks they tested by allowing connections with signaling encryption and integrity protection disabled~\cite{chlosta2019disabled}.

More directly related to our work, Zhang et al.\ investigated the exposure of user-plane tunnel endpoints and identified $173{,}298$ hosts that responded to GTP-U probes from the public Internet without requiring \acs{ipsec}/DTLS for those exchanges.
Across the full set of exposed GTP hosts, their reverse DNS analysis linked $326$ hostnames to Amazon and Akamai public clouds~\cite[Tables~2 and~4]{zhang2025invade}.
Lastly, Shaik et al.\ found weak isolation between the control and user planes in four of the six \ac{5gc} deployments they tested, including a commercial one, allowing user-plane traffic to reach control-plane components~\cite{shaik2025uncovering}. %
While these studies address plane segmentation in a disaggregated \ac{ran} only indirectly, they provide evidence that optional protections can go unused, including \acs{ipsec}/DTLS (which can help enforce plane segmentation, cf.~\S\ref{sec:bg-security}), and that weak or misconfigured policies can undermine isolation.

\textit{2. Expert assessment:}
We also consulted a Kubernetes deployment expert at a \ac{ran} software company, who described our threat model as ``very realistic'' and advised assuming that no optional security controls are in place in real-world 5G deployments.
Together, this evidence suggests that our threat model aligns with the security conditions of real-world 5G deployments.

\section{Circumventing Plane Segmentation}
\label{sec:residual}

Although operators often leave optional controls such as plane segmentation unused~(\S\ref{sec:transferability}), we now go one step further and show that even when it is enforced, the attacker can still seize the user plane.
This exposes a limitation of the controls 3GPP specifies today, which cannot contain a compromised \ac{cucp} even when fully deployed.
To show this, we slightly expand our threat model, assuming the attacker, in addition to compromising the (cloud-hosted) \ac{cucp}, controls a radio relay it can place between the victim and the network, a capability well studied in prior radio-layer attacks~\cite{rupprecht2019breaking,rupprecht2020imp4gt,erni2022adaptover,yang2019hiding}.

\subsection{Attack Design}
\label{sec:residual-design}
\begin{figure}[t]
\centering
\resizebox{\columnwidth}{!}{%
\begin{tikzpicture}[
  font=\figdetailfont,
  lane/.style={draw, rounded corners=1pt, fill=gray!12, minimum width=0.78cm,
               inner xsep=2pt, minimum height=0.42cm, font=\figlabelfont\bfseries},
  alane/.style={draw=red!55!black, rounded corners=1pt, fill=red!12,
                minimum width=0.78cm, inner xsep=2pt, minimum height=0.42cm,
                font=\figlabelfont\bfseries},
  amsg/.style={-{Latex[length=1.4mm]}, semithick, red!70!black},
  slink/.style={{Latex[length=1.4mm]}-{Latex[length=1.4mm]}, very thick, red!70!black},
  dlink/.style={{Latex[length=1.4mm]}-{Latex[length=1.4mm]}, semithick, dashed, red!70!black},
  tun/.style={{Latex[length=1.4mm]}-{Latex[length=1.4mm]}, very thick, blue!60!black},
  astep/.style={circle, draw=red!70!black, fill=red!10, inner sep=0.5pt, font=\figdetailfont\bfseries},
  mitm/.style={draw=red!70!black, fill=red!10, rounded corners=1pt, inner sep=1.5pt,
               font=\figdetailfont\bfseries, text=red!70!black},
]
  \def\xVU{0}\def\xMM{2.3}\def\xDU{5.6}\def\xCP{6.8}\def\xUP{7.4}
  \def\ybot{-2.95}
  \useasboundingbox (-0.6,0.35) rectangle (7.9,\ybot);
  \node[lane] at (\xVU,0) {UE};
  \node[alane] at (\xMM,0) {Radio Relay};
  \node[lane] at (\xDU,0) {DU};
  \node[lane] at (\xCP,0) {CU-CP};
  \node[lane] (cuup) at (\xUP,-2) {CU-UP};
  \foreach \x in {\xVU,\xMM,\xDU,\xCP}{\draw[gray!55, dashed] (\x,-0.21) -- (\x,\ybot);}
  \draw[gray!55, dashed] (cuup.south) -- (\xUP,\ybot);

  \node[astep] (s1) at (\xVU,-0.75) {1};
  \draw[dlink] (s1.east) -- node[above=-0.5pt,text=red!70!black]{establish MitM} node[below=-0.5pt,text=red!70!black]{\textit{U2N relay or radio relay}} (\xMM,-0.75);

  \node[astep] (s2) at (\xCP,-1.18) {2};
  \draw[amsg] (s2.west) -- node[above=-0.5pt,text=red!70!black]{RRC (via DU)} node[below=-0.5pt,text=red!70!black]{\textit{leaks victim UP keys}} (\xMM,-1.18);

  \node[circle,fill=red!70!black,inner sep=0.8pt,outer sep=0pt] (duf) at (\xDU,-2.0) {};
  \node[mitm] (mitm) at (\xMM,-2.0) {MitM};
  \node[astep, anchor=east] (s3l) at (mitm.west) {3};
  \node[astep, anchor=west] (s3r) at (mitm.east) {3};
  \draw[slink] (\xVU,-2.0) -- node[above=-0.5pt,text=red!70!black]{\textit{control \& \textcolor{blue!60!black}{user data}}} (s3l.west);
  \draw[slink] (s3r.east) -- node[above=-0.5pt,text=red!70!black]{Uu \textit{(relayed)}} (duf.west);
  \draw[amsg] (duf.east) -- node[above=-0.5pt,text=red!70!black]{control data} node[below=-0.5pt,text=red!70!black]{\textit{F1-C}} (\xCP,-2.0);
  \draw[tun,rounded corners=2pt] (duf.south) -- (\xDU,-2.65) -- node[above=-0.5pt,text=blue!60!black]{user data} node[below=-0.5pt,text=blue!60!black]{\textit{GTP-U (F1-U)}} (\xUP,-2.65);
\end{tikzpicture}%
}
\caption{By positioning a radio relay between the victim and the \ac{ran} and arming it with the keys, the attacker seizes the user plane despite segmentation.}
\label{fig:attack-u2n}
\end{figure}
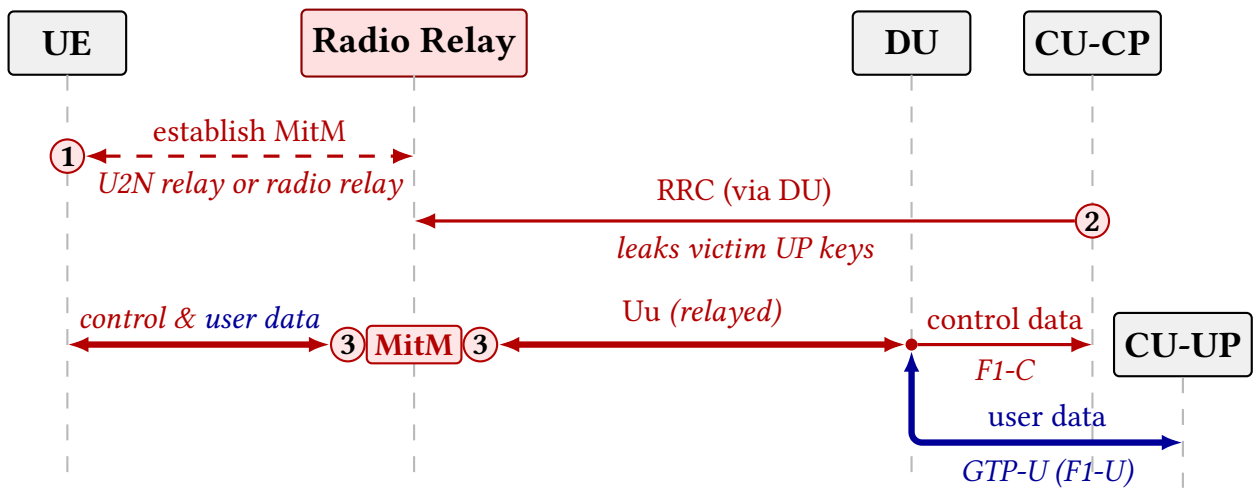

With strict segmentation, the \ac{cucp} can no longer reach the F1-U endpoints and thus cannot establish the direct \ac{mitm} of \S\ref{sec:atk-relay}, but it still derives and holds the victim's user-plane keys.
The core idea of this attack is to shift the decryption and modification of the victim's packets from the \ac{cucp} to an external radio relay the \ac{cucp} supplies with the victim's keys.
Fig.~\ref{fig:attack-u2n} depicts this idea in a simplified form.
First, the attacker places the radio relay on the victim's path~\designstep{1}, which it can do in two ways.
In the first, the radio relay advertises a fake base station overpowering the legitimate cell, so the victim attaches through it, as in the aLTEr relay~\cite{rupprecht2019breaking,rupprecht2020imp4gt}.
In the second, the compromised \ac{cucp} reconfigures the victim onto the radio relay using Layer-2 \ac{u2n} relaying~\cite{ts23304prose}, a feature meant to extend coverage to out-of-range \acp{ue} by routing their traffic through a nearby relay \ac{ue}, which the \ac{cucp} triggers with an \ac{rrc} Reconfiguration carried over the F1-C~\cite[\S8.4.2]{ts38473}.
Once the radio relay is in place, the \ac{cucp} leaks the victim's user-plane keys to the relay through the \ac{rrc} covert channel~(\S\ref{sec:atk-beyond})~\designstep{2}.
The victim's traffic now flows through the radio relay~\designstep{3} to the \ac{du}, which forwards user data to the \ac{cuup} over F1-U and control data to the \ac{cucp} over F1-C. 
At first the radio relay simply relays this traffic, and once it has received the keys from the \ac{cucp} through the \ac{rrc} covert channel~(\S\ref{sec:atk-beyond}), it decrypts \ac{pdcp} packets, modifies their contents, and re-encrypts before forwarding in either direction~\designstep{4}.

\begin{figure}[b]
\centering
\setlength{\fboxsep}{0pt}%
\fbox{\includegraphics[width=0.8\columnwidth]{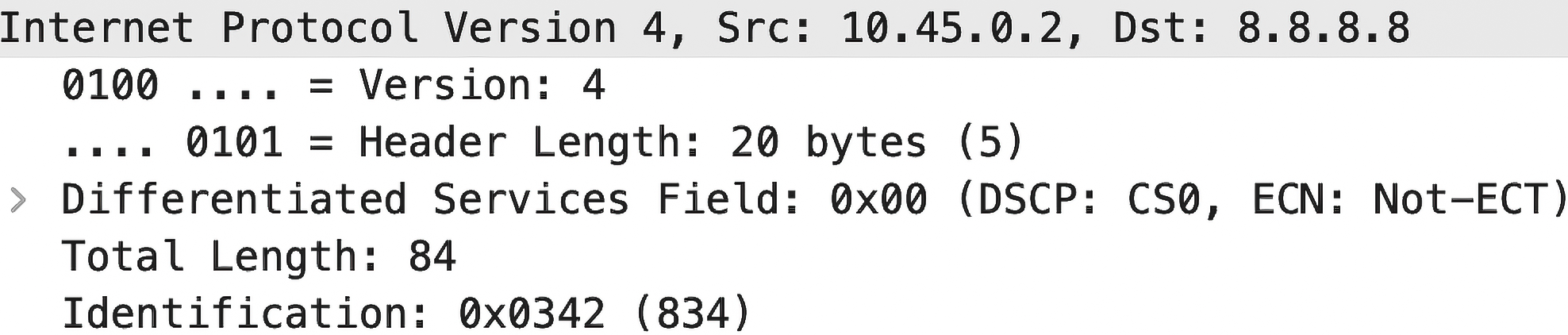}}\\[3pt]
\fbox{\includegraphics[width=0.8\columnwidth]{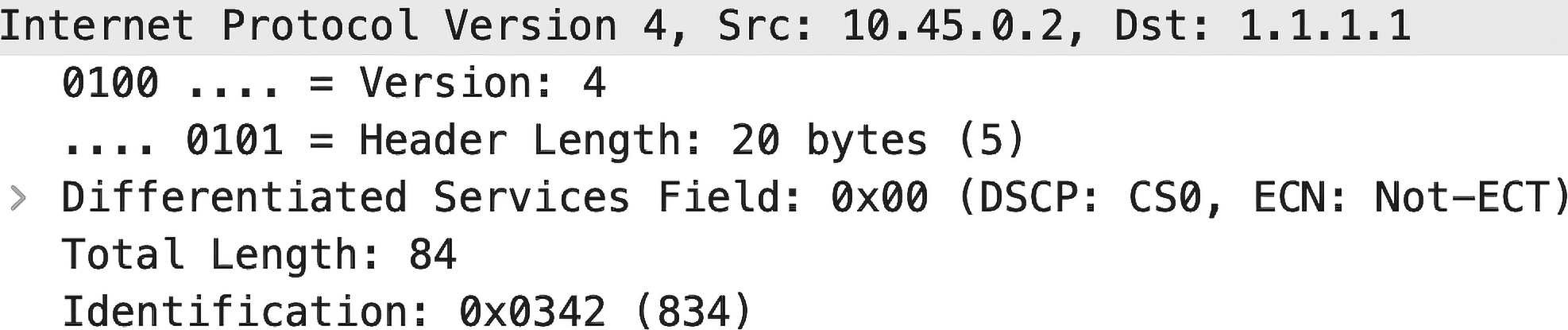}}
\caption{Wireshark captures show the victim's ICMP packet before (top) and after (bottom) the relay rewrites its destination from \texttt{8.8.8.8} to \texttt{1.1.1.1}.}
\label{fig:res-relay-packet}
\end{figure}

\subsection{Implementation and Validation}
\label{sec:residual-validation}

To implement the attack, we abstract from how the attacker places the relay on the victim's path, as this has been covered extensively in prior work~\cite{rupprecht2019breaking,rupprecht2020imp4gt}.
We instead establish a direct UDP tunnel between the victim \ac{ue} and the attacker-controlled relay, both srsRAN \acp{ue}, which forwards the victim's traffic to the network over Uu, standing in for the radio hop a relay would provide.
We modify the \ac{cucp} to encode the victim's user-plane keys in the \texttt{lateNonCriticalExtension} IE of an \emph{RRCSetup} message~\cite{ts38331} and to send the relay an \ac{rrc} Reconfiguration.
The malicious \ac{ue} then uses the existing \ac{pdcp} stack with the leaked keys to decrypt the victim's packets and re-encrypt modified traffic.

This attack achieves the same user-plane manipulation we demonstrated in \S\ref{sec:eval-results-up}, where we redirected a commercial \ac{ue}'s web browsing, even when strict segmentation is in place.
Since we operate only over emulated \acp{ue}, we instead demonstrate a ping redirection, which exercises the same decrypt, modify, and re-encrypt capability.
We validate the attack by having the victim continuously ping \texttt{8.8.8.8} over the relay.
After the key extraction, the relay redirects the victim's pings to \texttt{1.1.1.1} while preserving the payload (Fig.~\ref{fig:res-relay-packet}) and rewrites the reply source addresses so the victim still sees its original destination.

Since we abstract from how the \ac{mitm} is established, we can only reason about the detectability of this attack.
A fake base station relays the victim's traffic with the transmission behavior the network expects, so, as reported for aLTEr, it integrates into the infrastructure in a way that is hard to detect and evades existing rogue-base-station detection~\cite{rupprecht2019breaking}.
A \ac{u2n} placement, by contrast, reconfigures the victim through the \ac{du}, which logs the relay setup and the new path and thereby gives the operator an opportunity to flag the unexpected reconfiguration.

\subsection{Establishing a Radio Relay in Practice}
\label{sec:residual-impact}

In addition to a compromised \ac{cucp} (\S\ref{sec:transferability}), this attack assumes that the attacker operates a relay within radio range of the victim.
Prior radio-layer attacks have placed such relays in commercial networks through fake base stations, using only commodity software-defined radios and no network credentials~\cite{rupprecht2019breaking,rupprecht2020imp4gt,erni2022adaptover,yang2019hiding}.
Beyond this already established route, the compromised \ac{cucp} offers a second one that needs no fake base station, as it can itself switch the victim onto an attacker-controlled relay \ac{ue} through the standardized \ac{u2n} relaying it triggers over F1-C (\S\ref{sec:residual-design}).
This route depends on sidelink support, which commercial devices may not yet widely implement, but it turns relay placement from an external radio capability into a function of the compromised \ac{cucp} itself, sparing the attacker from operating a fake base station that must overpower the legitimate cell.
Given a compromised \ac{cucp}, the attack thus requires no relay capability beyond what prior attacks have demonstrated in commercial networks, while the leaked keys free it from their reliance on missing user-plane integrity protection.

\section{Countermeasures}
\label{sec:additional}

In the preceding section, we showed how an attacker can circumvent the optional 3GPP security controls. Defending against such an adversary therefore requires going beyond enabling these controls.
In this section, we discuss countermeasures, prioritizing the prevention of compromise~(\S\ref{sec:cm-compromise}) and, if the \ac{cucp} is compromised, containing the damage by limiting and detecting denial of service~(\S\ref{sec:cm-dos}) and protecting user-plane traffic~(\S\ref{sec:cm-user-plane}).

\subsection{Preventing Interface Compromise}
\label{sec:cm-compromise}
Preventing interface compromise means two things, keeping on-path attackers off the interfaces and keeping the end components themselves from being compromised.
The former is straightforward, as transport security over the interfaces locks out unauthorized parties.
To this end, 3GPP must make those controls mandatory to use, not only to support.
Preventing endpoint compromise is harder and requires adhering to best practices for cloud deployments.
Operators must contract trusted providers that strongly isolate the \ac{cucp} with least-privilege containers, dropped capabilities, and mandatory access control~\cite{nsa2021cloudisolate}, admit only signed images~\cite{sigstorepolicycontroller} attested at runtime~\cite{linuxipe,keylimeattestation}, and keep the host, runtime, and \ac{cucp} patched against the known vulnerabilities that are one avenue to compromise~\cite{nsa2021cloudlateral,iwaniuk2019runc,mcnamara2024leakyvessels}.
They should likewise harden the software supply chain against tampered dependencies~\cite{tiwari2022supply} and consider hosting the \ac{ran} in a private cloud under a zero-trust architecture, which makes a compromised \ac{cucp} both harder to achieve and harder to exploit unnoticed~\cite{mehrban2025integrating,ramezanpour2022intelligent}.

\subsection{Limiting and Detecting Denial of Service}
\label{sec:cm-dos}

Should the \ac{cucp} be compromised nevertheless, no defense fully prevents \ac{dos}, given its role in managing the lifecycle of \acp{ue}, so the best remaining option is to detect it.
First, the \ac{cuup} can detect attacks on its resources by monitoring E1 request counts and resource demands after decryption.
Limits on both the number of bearer contexts and the resources per request~\cite{enisa2022nfv} can prevent the \ac{cuup} from crashing, though it may still reject legitimate setups, limiting the disruption to a denial of new sessions.
By contrast, UE Context Release and F1 Reset cannot be blocked at all, as they are legitimate connection-management and failure-recovery messages seen throughout a normal network.
Because the compromised \ac{cucp}'s own logs cannot be trusted, operators must log independently and in real time at every other component, correlating records from the \ac{du}, \ac{cuup}, and core to expose inconsistencies such as a Reset without a preceding failure or bearer contexts without a matching \ac{pdu} session.
A cross-component intrusion-detection system can then flag these patterns, for which 5G-Spector~\cite{wen20245gspector} and Det-RAN~\cite{scalingi2024detran} are a good starting point.

\subsection{Protecting User-Plane Traffic}
\label{sec:cm-user-plane}
Network segmentation is the first line of defense against a compromised \ac{cucp} directly seizing the user plane~(\S\ref{sec:eval-results-up}).
Operators can enforce this separation with firewall rules that allow only authorized user-plane peers to reach F1-U tunnel endpoints~\cite{nsa2021cloudlateral}. %
Where certificate-based authentication is used, an allowlist can also exclude the \ac{cucp} even if it has valid credentials.
3GPP should standardize this with concrete guidelines and make it mandatory.
Segmentation still does not stop the extended attacker who controls a radio relay between the victim and the network (cf.\ \S\ref{sec:residual}).
The \ac{u2n} placement can be countered by validating every relay reconfiguration at the \ac{du} and the core against the victim's reported measurements and expected topology, rejecting any implausible configuration.
Where relaying is unused, operators should disable the feature at the \ac{cucp} and \ac{du} and rely on image integrity to keep a compromised \ac{cucp} from re-enabling it.
The fake-base-station placement evades these controls, but established fake-base-station defenses can contain it, such as signing broadcast system information or analyzing measurement reports for anomalous neighbors~\cite{tr33809}.
The most robust defense, effective against both relay placements, is to take the user-plane keys out of the \ac{cucp}'s control.
Keys provisioned sealed to the \ac{cuup} or end-to-end protection between the \ac{ue} and the \ac{upf}~\cite{gromovoy2024differentiated}, would leave the attacker able to divert, drop, and observe the flow of traffic, but not to read or modify its contents.
3GPP could standardize such scheme.

\section{Conclusion}
\label{sec:conclusion}

In cloud-native 5G deployments, the radio access network's central unit control plane (CU-CP) uses its E1 and F1-C control interfaces to configure the user-plane tunnels used to carry data between user devices and the core network.
Among the \ac{ran} components, the \ac{cucp} is particularly likely to be deployed on remote, shared cloud infrastructure to simplify network control~\cite{michaelides2026evaluation,michaelides2025secure,tr38806}.
In such deployments, failures in workload isolation make compromise a realistic threat~\cite{melette2022telcocloud,klement2024securing,avrahami2021finding}.
In this paper, we thus present the first systematic security analysis of E1 and F1-C assuming a compromised, cloud-hosted \ac{cucp}, applying STRIDE to every procedure in which it participates.
This yields 92 findings, from which we derive and validate 17 attacks in an open-source testbed.
Using only specification-conformant signaling, a compromised \ac{cucp} can deny service to a single \ac{ue} or an entire cell and cross the control/user plane boundary to intercept, decrypt, and modify user traffic even with \ac{pdcp} security enabled.
While plane segmentation would prevent this direct attack, we further show how an attacker can circumvent that protection by deploying a radio relay to which the compromised \ac{cucp} leaks the victim's user-plane keys. %
These findings highlight the limits of today's 3GPP security controls and the need to rethink how 5G protects user traffic by making transport protection and plane segmentation mandatory and exploring alternative designs, such as keeping user-plane keys outside the \ac{gnb} altogether.

\section*{Ethical Considerations and Findings Disclosure}
We evaluated all attacks in an isolated laboratory testbed, without interacting with operational networks or using real subscriber data.
As the attacks assume a compromised \ac{cucp}, they give outside attackers no new foothold, while operators and 3GPP gain a systematic account of what such a compromise enables.
We reported the specification-level findings through 3GPP's Coordinated Vulnerability Disclosure process.
We also reported the \ac{cuup} crash to the OCUDU maintainers and recommended safeguards such as resource checks.
We publish the findings and countermeasures to give operators the means to defend against a compromised \ac{cucp}, but withhold the attack code to avoid lowering the bar for misuse.

\clearpage
\bibliographystyle{ACM-Reference-Format-limit}
\bibliography{references}
\appendix
\section{Implemented Attacks and STRIDE}
\label{app:stride}

Table~\ref{tab:impl-attacks} summarizes the $17$ attacks we implement and validate (\S\ref{sec:eval}), with the procedures they abuse and the STRIDE categories they realize.
Table~\ref{tab:cucp-core} lists the 50 procedures that yielded at least one STRIDE.
The rationale for each mark,  is kept in our repository~\repourl.
\begin{table}[H]
\caption{The $17$ implemented attacks (\S\ref{sec:eval}), by consequence and abused
procedure. }%
\label{tab:impl-attacks}\centering\small
\setlength{\tabcolsep}{5pt}\renewcommand{\arraystretch}{0.95}
\begin{tabular}{@{}c l l@{}}
\toprule
 & \textbf{Attack} & \textbf{STRIDE}\\
\midrule
\multirow{11}{*}{\rotatebox[origin=c]{90}{\textbf{Compromised CU-CP alone}}}
 & Cell-wide DoS via F1 Reset & D\\
 & Cell-wide DoS via E1 Reset & D\\
 & Targeted DoS via UE Context Release & D\\
 & Targeted DoS via Bearer Context Release & D\\
 & Cell-wide DoS via E1 Setup blocking & D\\
 & CU-UP crash via resource exhaustion & D\\
 & Targeted DoS via uplink black-holing & D\\
 & Targeted DoS via downlink black-holing & D\\
 & Targeted DoS via security misconfiguration & D\\
 & Targeted DoS via bearer suspension & D\\
 & Full user-plane MitM via CU-CP relay & S T R I D E\\
\midrule
\multirow{6}{*}{\rotatebox[origin=c]{90}{\textbf{+ radio relay}}}
 & Full user-plane MitM via radio relay & S T R I D E\\
 & Charging fraud via GTP TEID switching & S I D\\
 & Information disclosure via RRC side-channel & I R\\
 & Eavesdropping via attacker UE & I R\\
 & UE impersonation via uplink injection & S R D E\\
 & Forced re-registration via downlink injection & S T R D E\\
\bottomrule
\end{tabular}
\end{table}

\providecommand{\yes}{\checkmark}

\begin{table}[H]
\caption{Per-procedure STRIDE enumeration under a compromised CU-CP, with the defining F1AP/E1AP clauses (Rel-19)~\cite{ts38473,ts37483}. \yes~marks an applicable category.}
\label{tab:cucp-core}\centering\small
\setlength{\tabcolsep}{4pt}
\begin{tabular}{@{}c l l cccccc@{}}
\toprule
 & \textbf{Procedure} & \textbf{Clause} & \textbf{S} & \textbf{T} & \textbf{R} & \textbf{I} & \textbf{D} & \textbf{E}\\
\midrule
\multirow{30}{*}{\rotatebox[origin=c]{90}{\textbf{F1AP}}}
 & F1 Setup                          & 8.2.3   & \yes &      &      & \yes & \yes &      \\
 & F1 Removal                        & 8.2.8   &      &      &      &      & \yes &      \\
 & Reset                             & 8.2.1   &      &      &      &      & \yes &      \\
 & gNB-DU Config.\ Update            & 8.2.4   & \yes &      &      & \yes & \yes &      \\
 & gNB-CU Config.\ Update            & 8.2.5   & \yes &      &      & \yes & \yes &      \\
 & System Inf.\ Delivery             & 8.6.1   &      &      &      & \yes &      &      \\
 & Write-Replace Warning             & 8.5.1   & \yes &      &      & \yes & \yes &      \\
 & PWS Cancel                        & 8.5.2   &      &      &      &      & \yes &      \\
 & Network Access Rate Reduction     & 8.2.9   &      & \yes &      &      & \yes &      \\
 & Resource Status Rep.\ Init.       & 8.2.10  &      &      &      &      & \yes &      \\
 & DL RRC Message Transfer           & 8.4.2   &      &      &      & \yes &      &      \\
 & UE Ctx.\ Setup                    & 8.3.1   & \yes & \yes & \yes & \yes & \yes & \yes \\
 & Broadcast Ctx.\ Setup             & 8.14.1  &      &      &      &      & \yes &      \\
 & Multicast Ctx.\ Setup             & 8.14.6  &      &      &      &      & \yes &      \\
 & UE Ctx.\ Modification             & 8.3.4   & \yes & \yes & \yes & \yes & \yes & \yes \\
 & Broadcast Ctx.\ Mod.              & 8.14.4  &      &      &      &      & \yes &      \\
 & Multicast Ctx.\ Mod.              & 8.14.9  &      &      &      &      & \yes &      \\
 & UE Ctx.\ Release                  & 8.3.3   &      &      &      & \yes & \yes &      \\
 & Broadcast Ctx.\ Release           & 8.14.2  &      &      &      &      & \yes &      \\
 & Multicast Ctx.\ Release           & 8.14.7  &      &      &      &      & \yes &      \\
 & Multicast Distrib.\ Setup         & 8.14.10 &      &      &      &      & \yes &      \\
 & Paging                            & 8.7.1   &      &      &      &      & \yes &      \\
 & Multicast Group Paging            & 8.14.5  &      &      &      &      & \yes &      \\
 & Trace Start                       & 8.8.1   &      &      &      & \yes & \yes &      \\
 & PRS Config.\ Exchange             & 8.13.17 &      &      &      &      & \yes &      \\
 & Pos.\ Measurement                 & 8.13.3  &      &      &      &      & \yes &      \\
 & E-CID Meas.\ Init.                & 8.13.12 &      &      &      &      & \yes &      \\
 & Pos.\ Assist.\ Inf.\ Control      & 8.13.1  &      &      &      & \yes &      &      \\
 & Pos.\ System Inf.\ Delivery       & 8.13.20 &      &      &      & \yes &      &      \\
 & PDC Meas.\ Init.                  & 8.15.1  &      &      &      &      & \yes &      \\
\midrule
\multirow{20}{*}{\rotatebox[origin=c]{90}{\textbf{E1AP}}}
 & Reset                             & 8.2.1   &      &      &      &      & \yes &      \\
 & gNB-CU-UP E1 Setup                & 8.2.3   &      &      &      &      & \yes &      \\
 & gNB-CU-CP E1 Setup                & 8.2.4   &      &      &      &      & \yes &      \\
 & gNB-CU-UP Config.\ Update         & 8.2.5   &      &      &      &      & \yes &      \\
 & gNB-CU-CP Config.\ Update         & 8.2.6   &      &      &      &      & \yes &      \\
 & E1 Release                        & 8.2.7   &      &      &      &      & \yes &      \\
 & Resource Status Rep.\ Init.       & 8.2.9   &      &      &      &      & \yes &      \\
 & Bearer Ctx.\ Setup                & 8.3.1   &      &      &      &      & \yes &      \\
 & Bearer Ctx.\ Modification         & 8.3.2   & \yes & \yes & \yes & \yes & \yes & \yes \\
 & Bearer Ctx.\ Mod.\ Required       & 8.3.3   &      &      &      &      & \yes &      \\
 & Bearer Ctx.\ Release              & 8.3.4   &      &      &      &      & \yes &      \\
 & Trace Start                       & 8.4.1   &      &      &      & \yes & \yes &      \\
 & IAB UP TNL Address Update         & 8.5.1   & \yes & \yes & \yes & \yes & \yes & \yes \\
 & IAB PSK Notification              & 8.5.2   &      &      &      &      & \yes &      \\
 & Broadcast Bearer Ctx.\ Setup      & 8.6.1.1 &      &      &      &      & \yes &      \\
 & Broadcast Bearer Ctx.\ Mod.       & 8.6.1.2 & \yes & \yes & \yes & \yes & \yes & \yes \\
 & Broadcast Bearer Ctx.\ Release    & 8.6.1.4 &      &      &      &      & \yes &      \\
 & Multicast Bearer Ctx.\ Setup      & 8.6.2.1 &      &      &      &      & \yes &      \\
 & Multicast Bearer Ctx.\ Mod.       & 8.6.2.2 & \yes & \yes & \yes & \yes & \yes & \yes \\
 & Multicast Bearer Ctx.\ Release    & 8.6.2.4 &      &      &      &      & \yes &      \\
\bottomrule
\end{tabular}
\end{table}

\end{document}